\let\kernelLabel\label
\documentclass[10pt,aps,prx,showpacs,twocolumn,superscriptaddress,longbibliography]{revtex4-2}
\let\label\kernelLabel
\usepackage{color}
\usepackage{bm}
\usepackage{glossaries}
\usepackage{orcidlink}
\usepackage{braket}
\usepackage{hyperref}
\hypersetup{
    colorlinks=true,
    linkcolor=blue,
    filecolor=magenta,
    urlcolor=red,
    citecolor=blue,
}

\def\LSCO{La$_{2-x}$Sr$_{x}$CuO$_{4}$}

\newacronym{XFEL}{XFEL}{x-ray free-electron laser}
\newacronym{JDOS}{JDOS}{joint density of states}
\newacronym{RIXS}{RIXS}{resonant inelastic x-ray scattering}
\newacronym{trARPES}{trARPES}{time-resolved angle-resolved photoemission}
\newacronym{trRIXS}{trRIXS}{time-resolved resonant inelastic x-ray scattering}
\newacronym{XAS}{XAS}{x-ray absorption spectroscopy}
\newacronym{trXAS}{trXAS}{time-resolved x-ray absorption spectroscopy}
\newacronym{FWHM}{FWHM}{full width at half maximum}
\newacronym{DFT}{DFT}{density functional theory}
\newacronym{UHB}{UHB}{upper Hubbard band}
\newacronym{ZSA}{ZSA}{Zaanen-Sawatzky-Allen}
\newacronym{ZRS}{ZRS}{Zhang-Rice singlet}
\newacronym{ED}{ED}{exact diagonalization}
\newacronym{CEF}{CEF}{crystal electric field}
\newacronym{2D}{2D}{two-dimensional}
\newacronym{TM}{TM}{transition-metal}

\newacronym{SCS}{SCS}{Spectroscopy and Coherent Scattering}
\newacronym{EXFEL}{EXFEL}{European XFEL}
\newacronym{MCPdet}{MCP}{microchannel plate}
\newacronym{ALL-MBE}{ALL-MBE}{atomic-layer-by-layer molecular beam epitaxy}
\newacronym{RHEED}{RHEED}{reflection high-energy electron diffraction}
\newacronym{AFM}{AFM}{atomic force microscopy}
\newacronym{hRIXS}{hRIXS}{Heisenberg RIXS}
\newacronym{CT}{CT}{charge-transfer}

\begin{document}

\title{Light-induced manipulation of oxygen hybridization in cuprates}

\author{A. Roll\,\orcidlink{0009-0007-6140-0242}}\email[]{aroll@bnl.gov}
\affiliation{Condensed Matter Physics and Materials Science Department, Brookhaven National Laboratory, Upton, New York 11973, USA}

\author{L. Wang\,\orcidlink{0009-0004-6076-3613}}
\affiliation{Department of Chemistry, Emory University, Atlanta, Georgia 30322, USA}

\author{X. Luo\,\orcidlink{0000-0002-5471-053X}}
\affiliation{Condensed Matter Physics and Materials Science Department, Brookhaven National Laboratory, Upton, New York 11973, USA}

\author{S. F. R. TenHuisen\,\orcidlink{0000-0002-4379-7035}}
\affiliation{Department of Physics, Harvard University, Cambridge, MA, USA}
\affiliation{John A. Paulson School of Engineering and Applied Sciences, Harvard University, Cambridge, Massachusetts 02138, USA}

\author{J. Hales\,\orcidlink{0009-0009-9783-1081}}
\affiliation{Department of Chemistry, Emory University, Atlanta, Georgia 30322, USA}

\author{B. Zager\,\orcidlink{0000-0001-7436-4040}}
\author{T. Kim\,\orcidlink{0000-0002-9216-2108}}
\affiliation{National Synchrotron Light Source II, Brookhaven National Laboratory, Upton, New York 11973, USA}

\author{J. Sears\,\orcidlink{0000-0001-6524-8953}}
\affiliation{Condensed Matter Physics and Materials Science Department, Brookhaven National Laboratory, Upton, New York 11973, USA}
\author{W. He\,\orcidlink{0000-0003-3522-3899}}
\affiliation{Condensed Matter Physics and Materials Science Department, Brookhaven National Laboratory, Upton, New York 11973, USA}
\affiliation{Stanford Institute for Materials and Energy Sciences, SLAC National Accelerator Laboratory, Menlo Park, CA 94025, USA}

\author{F. Glerean\,\orcidlink{0000-0003-2499-6386}}
\author{X. He\,\orcidlink{0000-0001-6603-2388}}
\author{Q. Li\,\orcidlink{0000-0001-8891-260X}}
\author{R. M. Konik\,\orcidlink{0000-0003-1209-6890}}

\affiliation{Condensed Matter Physics and Materials Science Department, Brookhaven National Laboratory, Upton, New York 11973, USA}

\author{T. C. Asmara\,\orcidlink{0000-0002-1359-734X}}
\author{S. Parchenko\,\orcidlink{0000-0002-4320-4957}}
\affiliation{European XFEL, Holzkoppel 4, 22869 Schenefeld, Germany}
\author{G. Merzoni\,\orcidlink{0009-0005-1151-8483}}
\affiliation{Dipartimento di Fisica, Politecnico di Milano, piazza Leonardo da Vinci 32, I-20133 Milano, Italy}
\affiliation{European XFEL, Holzkoppel 4, 22869 Schenefeld, Germany}
\author{B. E. Van Kuiken\,\orcidlink{0000-0002-3650-7765}}
\affiliation{European XFEL, Holzkoppel 4, 22869 Schenefeld, Germany}

\author{L. Mercadier\,\orcidlink{0000-0003-0606-0461}}
\affiliation{European XFEL, Holzkoppel 4, 22869 Schenefeld, Germany}
\affiliation{CEA, IRFM, F-13108 Saint-Paul-lez-Durance, France}

\author{N. Gerasimova\,\orcidlink{0009-0000-0486-367X}}
\author{R. Carley\,\orcidlink{0000-0002-0015-7089}}
\author{Y.-P. Chang\,\orcidlink{0000-0002-2967-8910}}
\author{G. Mercurio\,\orcidlink{0000-0003-4221-6670}}
\author{J. Schlappa\,\orcidlink{0000-0003-3343-9119}}
\author{A. Scherz\,\orcidlink{0000-0001-8187-7178}}
\affiliation{European XFEL, Holzkoppel 4, 22869 Schenefeld, Germany}

\author{I. Bo\v{z}ovi\'{c}\,\orcidlink{0000-0001-6400-7461}}
\affiliation{Condensed Matter Physics and Materials Science Department, Brookhaven National Laboratory, Upton, New York 11973, USA}

\author{V. Bisogni\,\orcidlink{0000-0002-7399-9930}}
\affiliation{National Synchrotron Light Source II, Brookhaven National Laboratory, Upton, New York 11973, USA}

\author{M. Mitrano\,\orcidlink{0000-0002-0102-0391}}\email[]{mmitrano@g.harvard.edu}
\affiliation{Department of Physics, Harvard University, Cambridge, MA, USA}

\author{Y. Wang\,\orcidlink{0000-0003-1736-0187}}\email[]{yao.wang@emory.edu}
\affiliation{Department of Chemistry, Emory University, Atlanta, Georgia 30322, USA}
\author{M.~P.~M.~Dean\,\orcidlink{0000-0001-5139-3543}}\email[]{mdean@bnl.gov}
\affiliation{Condensed Matter Physics and Materials Science Department, Brookhaven National Laboratory, Upton, New York 11973, USA}

\date{\today}

\begin{abstract}
Optical dressing is well established as a means of controlling electronic bands in weakly correlated materials, but how it modifies local orbital energies in strongly correlated systems remains unresolved. In cuprates, the interplay between copper and oxygen states governs the low-energy electronic and magnetic properties and can be probed through charge-transfer transitions between these orbitals. Here we use time-resolved resonant inelastic x-ray scattering at the oxygen $K$-edge to track these transitions in La$_{2-x}$Sr$_x$CuO$_4$ across superconducting and overdoped metallic regimes. Femtosecond photoexcitation promptly increases the charge-transfer energy scale, opposite to its decrease under equilibrium hole doping. This transient increase grows with hole doping, while the low-energy plasmon softens and broadens. Many-body simulations of a three-band Hubbard model reproduce the charge-transfer hardening, and Floquet theory supports optical dressing as the leading mechanism in the simulated response. Our results identify the manipulation of metal--ligand energies as a key route for extending optical Hamiltonian engineering to strongly correlated electronic states.
\end{abstract}

\glsresetall{} 

\maketitle

Optical Hamiltonian engineering uses light to modify the electronic parameters of a material, offering a route to transiently control quantum states \cite{giannetti2016ultrafast, delatorre2021colloquium, zong2023emerging, xu2025timedomain}. For an uncorrelated material with well-defined Bloch bands, Floquet theory describes how a periodic optical drive dresses the Bloch states, modifying their dispersions and generating band replicas separated by the photon energy \cite{oka2019floquet}. This Floquet description is well established in weakly correlated materials, where \gls*{trARPES} directly probes the light-induced changes in the band structure \cite{boschini2024timeresolved}. Observations of modified band hybridization and transient band replicas \cite{wang2013observation, ito2023buildup}, including Floquet engineering of the graphene band structure \cite{merboldt2025observation, choi2025observation, Lesko2026optical}, illustrate how optical driving can reshape electronic structure.

\begin{figure}
    \centering
    \includegraphics{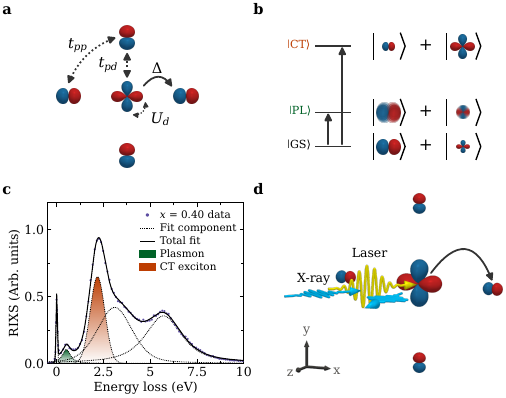}
    \caption{\textbf{Probing the \gls*{CT} energy in cuprates with \gls*{RIXS}.}
    \textbf{a}, Schematic of the electronic structure of the cuprates featuring Cu $3d_{x^2-y^2}$ and oxygen $2p_\sigma$ orbitals whose electronic interactions involve Cu--O hopping $t_{pd}$, O--O hopping $t_{pp}$, Coulomb repulsion $U_d$, and the bare \gls*{CT} energy $\Delta$, which encodes the cost of the local process $3d^9 \rightarrow 3d^{10}\underline{L}$ (where $\underline{L}$ denotes an oxygen hole).
    \textbf{b}, The ground state $\ket{\mathrm{GS}}$ features predominantly O $2p_\sigma$ holes hybridized with Cu states, forming \acrfull*{ZRS} states \cite{zhang1988effective, chen1992outofplane}. Low-energy collective charge or plasmonic excitations, represented by $\ket{\mathrm{PL}}$, disturb this ground-state configuration. The higher-energy \gls*{CT} exciton, labeled $\ket{\mathrm{CT}}$, redistributes hole character between Cu and O orbitals.
    \textbf{c}, Equilibrium \gls*{RIXS} spectrum, with the plasmon and \gls*{CT} exciton contributions highlighted in green and orange, respectively.
    \textbf{d}, Schematic of the experiment. A laser pulse modifies the electronic properties of \LSCO{}, and \gls*{trRIXS} probes transitions from $\ket{\mathrm{GS}}$ to the collective charge excitation $\ket{\mathrm{PL}}$ and the local \gls*{CT} exciton (black arrow) $\ket{\mathrm{CT}}$.
    }
    \label{fig_intro}
\end{figure}
\glsreset{CT} 

\begin{figure*}
    \centering
    \includegraphics{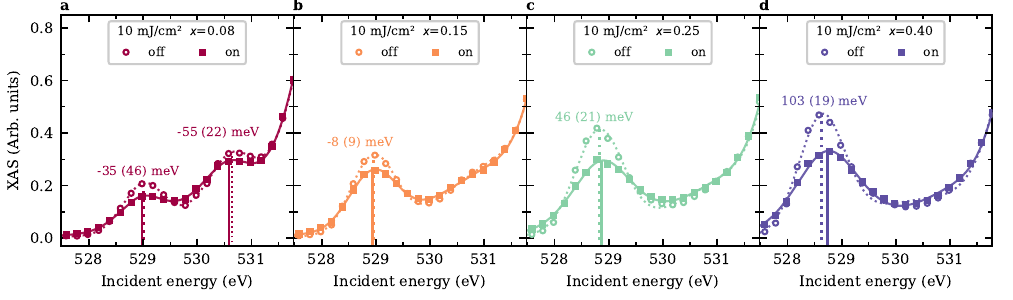}
    \caption{\textbf{Time-resolved x-ray absorption spectroscopy.}
    Laser-on (solid squares) and laser-off (open circles) \gls*{trXAS} spectra taken at $t=0.1$~ps and a fluence of 10~mJ/cm$^2$ for the different doping levels, namely \textbf{a}, $x=0.08$, \textbf{b}, $x=0.15$, \textbf{c}, $x=0.25$ and \textbf{d}, $x=0.40$, with their corresponding fits (Supplementary Note 3). The fitted \gls*{ZRS} positions are highlighted, with dotted (continuous) vertical lines denoting equilibrium (transient) energies. Numerical values above each peak represent changes in energy, with positive values indicating hardening. Uncertainties in parentheses denote 1-$\sigma$ confidence intervals from the fits. Pump-induced hardening of the \gls*{ZRS} peak is seen for $x=0.25$ and $0.40$. The \gls*{UHB} positions are highlighted for $x=0.08$, where the peak softens under photoexcitation.}
    \label{fig_trXAS}
\end{figure*}

Extending optical Hamiltonian engineering to strongly correlated quantum materials requires going beyond a single-particle band description to account for strong local Coulomb interactions and many-body excitations \cite{giannetti2016ultrafast, delatorre2021colloquium, murakami2025photoinduced}. Cuprates provide a canonical setting for this challenge, hosting competing electronic phases that can be manipulated with light \cite{fausti2011lightinduced, forst2014melting, padma2025symmetryprotected}. The \gls*{CT} energy, which reflects the copper and oxygen orbital energies and their hybridization as shown in Fig.~\ref{fig_intro}a, is a central parameter in their electronic structure, as it governs the strength of magnetic superexchange and is widely considered key to high-temperature superconductivity \cite{weber2012scaling, rybicki2016perspective, omahony2022on}. Establishing how light modifies this \gls*{CT} energy requires direct, selective spectroscopic access to local many-body excitations.

\Acrfull*{RIXS} can access local \gls*{CT} excitons between hybridized Cu $3d_{x^2-y^2}$ and O $2p_\sigma$ states (Fig.~\ref{fig_intro}b). At the oxygen $K$-edge, coherent scattering through a core-hole intermediate state combines orbital selectivity with enhanced sensitivity to local many-body excitations, whose energies are encoded in the scattered photon's energy loss \cite{ament2011resonant, mitrano2024exploring}. The core-hole interaction makes \gls*{RIXS} particularly sensitive to local Cu--O \gls*{CT} excitons \cite{zaanen1985band, zaanen1987the} (Fig.~\ref{fig_intro}c), a local excitonic response distinct from the unbound electron-hole continuum accessed by optical absorption \cite{harada2002unique, okada2002copperrelated, matsubayashi2023numerical, shen2022role}. The same measurement also captures a low-energy plasmon around 0.5~eV. With the development of \glspl*{XFEL} and dedicated spectrometers, time-resolved \gls*{RIXS} (\gls*{trRIXS}) extends this local, orbital-selective probe to ultrafast timescales \cite{dean2016ultrafast, merzoni2025photogenerated, jost2026collective}, allowing light-induced changes in Cu--O states to be followed alongside the low-energy collective charge response in a pump--probe experiment (Fig.~\ref{fig_intro}d).

Here we demonstrate coherent, reversible control of the \gls*{CT} energy in the canonical cuprate \LSCO{}. We use intense 800~nm laser pulses with a photon energy just below the \gls*{CT} energy scale to manipulate the Cu $3d_{x^2-y^2}$ and O $2p_\sigma$ states and renormalize their interactions. Using O $K$-edge \gls*{trRIXS}, we find that photoexcitation transiently hardens the Cu--O \gls*{CT} exciton, opposite to its evolution under equilibrium hole doping. The hardening of the \gls*{CT} exciton and the softening of the plasmon reveal distinct responses of local orbital states and collective charge dynamics. Many-body simulations of a three-band Hubbard model reproduce the \gls*{CT} hardening, and Floquet theory identifies optical dressing as the primary mechanism underlying the simulated response. These results establish a route to optically manipulate local orbital wavefunctions in a strongly correlated material.

\section*{Transient x-ray absorption}

We studied \LSCO{} films grown by \gls*{ALL-MBE} from the underdoped to the overdoped regime ($x=0.08$--$0.40$; Methods). Sample characterization is provided in Supplementary Note 1. Equilibrium \gls*{XAS} and \gls*{RIXS} spectra are presented in Supplementary Note 2. We drive these samples with 800~nm pulses (1.55~eV) just below the \gls*{CT} exciton near 2~eV \cite{uchida1991optical} with polarization in the CuO$_2$ plane and fluences up to 10~mJ/cm$^2$.

Time-resolved O $K$-edge \gls*{XAS} offers a first look at how the pump perturbs the unoccupied O $2p$ states and the resonant states for \gls*{RIXS}. Without the pump, two pre-edge peaks appear near 529 and 530.5~eV: the \acrfull*{ZRS}, of hybridized O $2p$ and Cu $3d_{x^2-y^2}$ character, and the \acrfull*{UHB} \cite{zhang1988effective, chen1991electronic, chen2013doping, brookes2015stability}. Doping shifts weight from the \gls*{UHB} to the \gls*{ZRS} \cite{chen1991electronic, chen2013doping, brookes2015stability}, so the \gls*{UHB} is clearly resolved only in the most underdoped sample.

Upon excitation, both absorption pre-edge peaks broaden (Fig.~\ref{fig_trXAS}; Supplementary Note 3). At low hole concentrations, the \gls*{ZRS} energy is unchanged within experimental sensitivity (Fig.~\ref{fig_trXAS}a,b), while in the most underdoped sample the \gls*{UHB} softens, in agreement with prior observations in La$_{1.905}$Ba$_{0.095}$CuO$_4$ \cite{baykusheva2022ultrafast}. At higher hole concentrations, however, the \gls*{ZRS} undergoes a pronounced reduction in intensity and hardening (Fig.~\ref{fig_trXAS}c,d). Since the \gls*{ZRS} arises from Cu--O hybridization, this suggests that these states are being modified transiently, either in terms of their energies or hopping. Absorption alone cannot settle this, however: the core hole it leaves behind both pulls on the valence states, shifting their energies, and blurs the spectra through its short lifetime \cite{frati2020oxygen}. \Gls*{RIXS} avoids both effects because its final states contain no core hole, so we tune the incident x-ray energy to the \gls*{ZRS} resonance and turn to \gls*{trRIXS} for the remainder of this work.

\begin{figure*}[tp]
    \centering
    \includegraphics{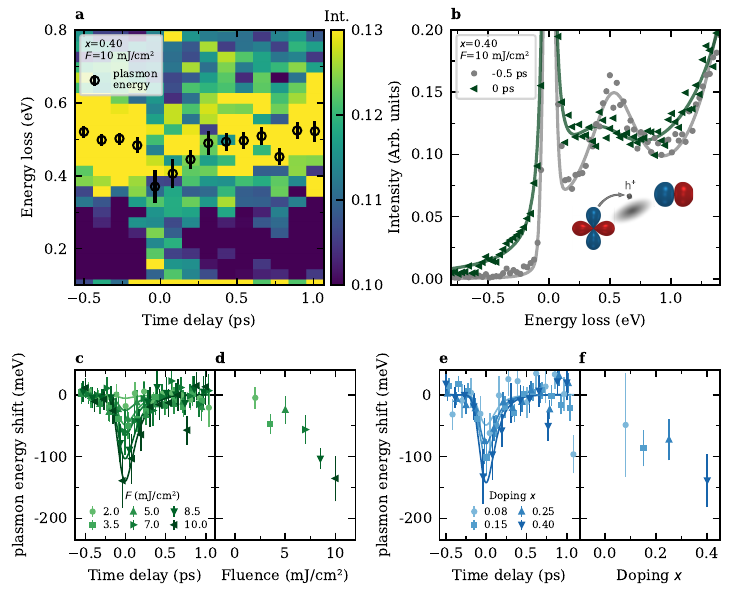}
    \caption{\textbf{Damping of in-gap charge excitations.}
    \textbf{a}, \gls*{trRIXS} intensity map as a function of energy loss and time delay in the in-gap energy range for a doping $x=0.40$ and a fluence $F=10~\mathrm{mJ/cm^2}$. Black circles indicate the plasmon peak positions extracted from fits at each delay. Data at each time delay are normalized to a constant total intensity in the $-2$--12~eV region in order to make broadening and energy shifts more visible.
    \textbf{b}, Representative \gls*{trRIXS} fits of panel \textbf{a} at two delays, $t=-0.5$~ps (gray) and $t=0$~ps (green). Dots stand for experimental data, whereas solid lines stand for spectra fits. The plasmon softens and broadens near temporal overlap. The inset cartoon illustrates the underlying excitation of charge in the gap below the \gls*{CT} exciton.
    \textbf{c}, Plasmon energy shift versus delay for $x=0.40$ at different fluences; solid lines are fits to the extracted peak positions. \textbf{d}, Maximum plasmon energy shift at temporal overlap as a function of fluence, extracted from fits of panel \textbf{c}, showing a larger magnitude of softening with increasing fluence.
    \textbf{e}, Plasmon energy shift versus delay for different dopings at fixed fluence $F=10~\mathrm{mJ/cm^2}$; solid lines represent the fits.
    \textbf{f}, Maximum plasmon energy shift at temporal overlap as a function of doping, extracted from fits of panel \textbf{e}. All time-dependent traces were fitted using the model defined in Supplemental note 4. Error bars are 1-$\sigma$ confidence intervals evaluated from the fitting.}
    \label{fig_plasmon}
\end{figure*}

\begin{figure*}[ht!]
    \centering
    \includegraphics{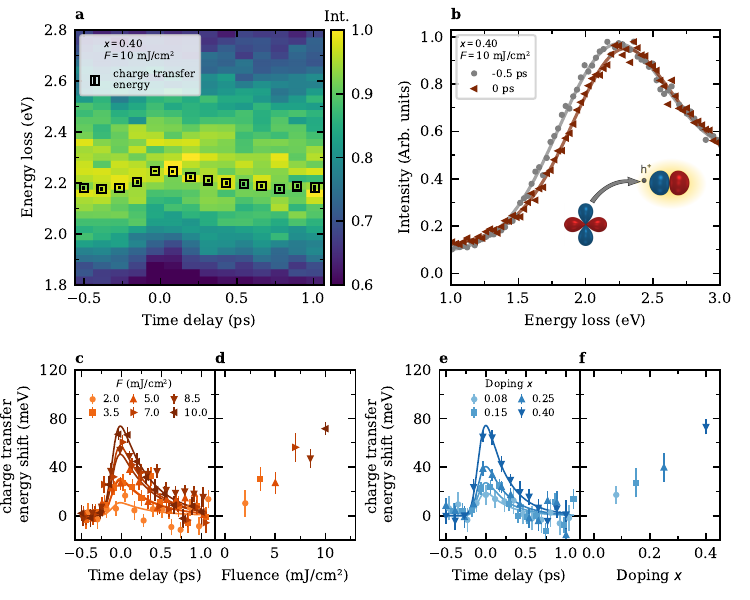}
    \caption{\textbf{Photoinduced charge-transfer dynamics.}
    \textbf{a}, \gls*{trRIXS} intensity map as a function of energy loss and time delay around the \gls*{CT} exciton energy range, for a doping $x=0.40$ and a fluence $F=10~\mathrm{mJ/cm^2}$. The spectrum at each time delay is normalized to a constant total intensity. Black squares indicate the \gls*{CT} peak positions extracted from fits at each delay, emphasizing a transient hardening.
    \textbf{b}, Representative \gls*{trRIXS} fits of panel \textbf{a} at two delays, $t=-0.5$~ps (gray) and $t=0$~ps (red); the inset cartoon illustrates the \gls*{CT} process $3d^9 \rightarrow 3d^{10}\underline{L}$.
    \textbf{c}, \gls*{CT} energy shift versus delay for $x=0.40$ at different fluences; solid lines are fits to the extracted peak positions. \textbf{d}, Maximum \gls*{CT} energy shift at temporal overlap as a function of fluence, extracted from fits of panel \textbf{c}.
    \textbf{e}, \gls*{CT} energy shift versus delay for different dopings at fixed fluence $F=10~\mathrm{mJ/cm^2}$; solid lines represent the fits. \textbf{f}, Maximum \gls*{CT} energy shift at temporal overlap as a function of doping, extracted from fits of panel \textbf{e}. The magnitude of the \gls*{CT} hardening increases with fluence and doping.}
    \label{fig_CT}
\end{figure*}

\begin{figure*}
    \centering
    \includegraphics{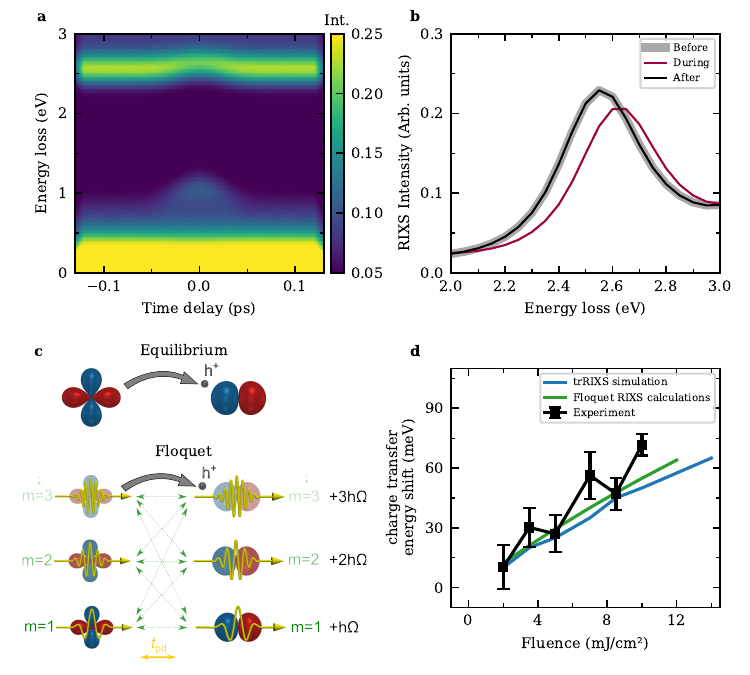}
    \caption{\textbf{Theory of light-induced manipulation of charge-transfer energy.}
    \textbf{a}, Simulation of O $K$-edge \gls*{trRIXS} based on a three-band Hubbard model relevant to overdoped \LSCO{} at a fluence of 14~mJ/cm$^2$. The results show a transient population of the in-gap states and renormalization of the \gls*{CT} exciton during the laser pulse.
    \textbf{b}, Line cuts of panel \textbf{a} demonstrating a hardening of order $70$~meV of the \gls*{CT} exciton during the laser pulse.
    \textbf{c}, Floquet dressing mechanism. The \gls*{CT} energy under photoexcitation can be conceptualized in terms of a superposition of interacting virtual states (green arrows) in which $m$ photons have been absorbed to modify $t_{pd}$. At 800~nm, the pump is below the \gls*{CT} energy scale and the sum of the virtual states causes the observed increase in energy.
    \textbf{d}, Laser fluence dependence of \gls*{CT} exciton hardening. Experimental peak shifts (black) are compared with the time-dependent \gls*{trRIXS} simulation (blue) and the many-body Floquet \gls*{RIXS} calculation (green). Both calculations reproduce the increase in hardening with fluence. The agreement between the two calculations indicates that optical dressing accounts for most of the simulated hardening.
    }
    \label{fig_theory}
\end{figure*}

\section*{Collective charge excitations of ZRS states}
We first examine the collective charge response of the driven state with \gls*{trRIXS}, before turning to the \gls*{CT} exciton that encodes the Cu--O site energies and hopping. The feature near 0.5~eV grows strongly with hole doping and arises from in-gap charge excitations of the doped holes (Supplementary Fig.~6b), which momentum-dependent studies have identified as an acoustic plasmon \cite{nag2020detection, hepting2023evolution, shen2026observation}. Modification of the plasmon reflects changes in the ground-state \gls*{ZRS} wavefunction. Figure~\ref{fig_plasmon}a,b displays the most overdoped sample at the highest fluence, where the initially well-defined plasmon rapidly becomes heavily damped. This effect is sufficiently strong to manifest as a pronounced shoulder on the elastic line in the energy-gain region, reminiscent of recent \gls*{trRIXS} results on electron-doped cuprates \cite{jost2026collective}.

Figure~\ref{fig_plasmon}c--f examines the fluence and doping dependence of this transient response. The plasmon energy shift increases approximately linearly in magnitude with fluence, reaching about $-150$~meV at the highest fluence.  The plasmon softens at all dopings, most strongly in the most overdoped sample (Fig.~\ref{fig_plasmon}f); toward low doping the uncertainties grow as the in-gap excitations weaken and ultimately disappear in the undoped limit \cite{hepting2023evolution} (cf.\ Supplementary Note 4).

\section*{Transient modification of charge-transfer exciton energy}
The fingerprint of light-induced dressing of electronic states is encoded in the charge-transfer exciton in the 1.8--2.8~eV energy window (Fig.~\ref{fig_CT}), which probes transitions from the \gls*{ZRS} ground state to the \gls*{CT} excited states. Photoexcitation at 10~mJ/cm$^2$ promptly hardens the \gls*{CT} exciton by $72(5)$~meV at pump--probe overlap (Fig.~\ref{fig_CT}a,b). The shift sets in within about $100$~fs, comparable to the experimental time resolution of 115~fs (Methods), and corresponds to a transient renormalization of $3.5\%$ of the equilibrium \gls*{CT} peak energy. As illustrated by the inset cartoon in Fig.~\ref{fig_CT}b, the \gls*{CT} process transfers a hole from Cu to the surrounding O orbitals. The hardening therefore shows that light can reshape the role of oxygen states in cuprates on femtosecond timescales, a key result of this work.

Figure~\ref{fig_CT}c--f summarizes the fluence and doping dependence of the \gls*{CT} energy shift. The maximum \gls*{CT} hardening increases systematically with both fluence (Fig.~\ref{fig_CT}c,d) and hole doping (Fig.~\ref{fig_CT}e,f). Taken together, these observations establish a photoinduced renormalization of the \gls*{CT} exciton energy.

\section*{Light-induced manipulation of oxygen states}

What is the origin of the observed transient modification of the \gls*{CT} energy? The observed hardening of the \gls*{CT} exciton contrasts with the softening induced by equilibrium hole doping (Supplementary Note 2), suggesting that effective photo-doping cannot account for the transient response. Dynamical screening of the on-site Cu Coulomb repulsion $U_d$ by photoexcited carriers is known to renormalize the electronic structure of correlated materials \cite{golez2015dynamics,tancognedejean2018ultrafast,baykusheva2022ultrafast}. In underdoped La$_{1.905}$Ba$_{0.095}$CuO$_4$, this mechanism manifests as a softening of the \gls*{UHB}, leaving the \gls*{ZRS} energy essentially unchanged \cite{baykusheva2022ultrafast}, consistent with the transient \gls*{UHB} softening observed in our most underdoped sample (Fig.~\ref{fig_trXAS}a). A decrease in $U_d$ would, however, slightly soften the \gls*{CT} exciton, and thus cannot account for the observed hardening (Fig.~\ref{fig_CT}).
To establish the microscopic origin of the observed charge-transfer hardening and its connection to Cu--O hybridization, we investigate the light-driven electronic dynamics within a three-band Hubbard model.

We calculate the \gls*{trRIXS} spectra using a three-band Hubbard model that explicitly includes local Coulomb interactions and Cu--O hopping, as well as the pump field and the core-hole intermediate state (Methods), with well-established parameters drawn from equilibrium studies of cuprates \cite{chen2013doping}. The cluster incorporates the Cu $3d_{x^2-y^2}$ and O $2p_{x/y}$ Wannier orbitals illustrated in Fig.~\ref{fig_intro}a, at a doping of $x=0.5$ approximating the experimental overdoped sample at $x=0.40$ (Methods); the doping dependence lies beyond the reach of this cluster approach. As shown in Fig.~\ref{fig_theory}a, this many-body calculation captures the \gls*{CT} exciton around 2~eV. The low-energy plasmon involves long-range interactions whose detailed properties cannot be accurately captured by the small-cluster simulation with local interactions, and high-energy transitions such as those around 6~eV involve other orbitals, so these features do not appear in the theoretical spectrum. Thus, we restrict ourselves to the comparison of the charge-transfer peak in the following discussion.

The time-dependent cluster simulation at high fluence shows a transient population of in-gap states (Fig.~\ref{fig_theory}a) and a shift of the \gls*{CT} peak to higher energy during the pulse (Fig.~\ref{fig_theory}b). Figure~\ref{fig_theory}d compares the numerical \gls*{trRIXS} simulation (blue line) and measured peak shifts as a function of fluence. At 10~mJ/cm$^2$, the model predicts a shift of approximately 50~meV, compared with the experimentally measured $72(5)$~meV. Without introducing any ad hoc parameters, the model reproduces the observed trend toward stronger charge-transfer hardening at higher pump fluence.

To determine the contribution of optical dressing to the simulated hardening, we compare the full time-dependent calculation with the response of an effective Floquet Hamiltonian. Floquet theory exploits the time periodicity of a driven Hamiltonian, analogous to how Bloch's theorem exploits spatial periodicity in a crystal. Near the center of the pump pulse, Floquet theory approximates the periodically driven three-band model by an effective time-independent Hamiltonian \cite{oka2019floquet}. Such optical-dressing effects have previously been reported across a variety of materials \cite{wang2013observation,ito2023buildup,shan2021giant}. Here, we compute the \gls*{RIXS} response of the full many-body Floquet Hamiltonian near the center of the pump pulse (Methods). This calculation closely reproduces the fluence-dependent hardening of the full time-dependent simulation (Fig.~\ref{fig_theory}d), identifying optical engineering of the Hamiltonian as the primary mechanism underlying the simulated response.

To provide a more intuitive explanation of the Floquet-dressing effects, we also consider a second-order high-frequency expansion of the dressed Hamiltonian \cite{eckardt2015highfrequency} and project it to the original form of the three-band Hubbard model, in which the pump renormalizes the site energies, hopping and interaction strengths of the three-band model (Supplementary Note 5). This projection accounts for about 70\% of the many-body Floquet result; the remainder arises from non-negligible higher-order terms, because the pump photon energy of 1.55~eV is not large compared with the \gls*{CT} exciton energy.

Within this expansion, the photon-induced hardening acquires an intuitive Cu--O picture. Physically, the pump field drives a virtual oscillation of hole density between the Cu $3d_{x^2-y^2}$ and O $2p_\sigma$ orbitals at the optical frequency. Averaged over an optical cycle, this oscillatory motion of charge renormalizes the Cu--O hopping, while second-order virtual photon processes shift the effective Cu and O orbital energies and their interactions, as illustrated conceptually in Fig.~\ref{fig_theory}c. Because these second-order processes connect the copper $d$ and oxygen $p$ orbitals in every Floquet sector (labeled by $m$), they generate an effective level repulsion between them. This dressing is primarily reflected in the charge-transfer energy $\Delta=E(d^{10}\underline{L})-E(d^9)$, whose offset reflects the photon-dressed level repulsion (Supplementary Note 5). As a result, the hybridized ground state $\ket{\mathrm{GS}}$ of Fig.~\ref{fig_intro}b acquires a different balance of interacting Cu and O character, reshaping the wavefunction and raising the energy needed to reach $\ket{\mathrm{CT}}$.

\section*{Discussion}

Experiment and theory point to a consistent picture of how light reshapes Cu--O states in \LSCO{}. Time-resolved oxygen $K$-edge \gls*{RIXS} reveals a transient hardening of the \gls*{CT} exciton that grows with fluence and hole doping, opposite to the softening produced by equilibrium hole doping. Dynamical screening and an effective increase in hole concentration would both soften this exciton, whereas many-body calculations with established equilibrium parameters reproduce the sign and approximate magnitude of the hardening, and comparison with an effective Floquet Hamiltonian identifies optical dressing as the main mechanism in the simulated response. The hardening rises within the time resolution, following the pump field, consistent with a coherent reshaping of the Cu--O wavefunction. The measured shift decays more slowly than the pump envelope (Fig.~\ref{fig_CT}c,e), likely reflecting the relaxation of photoexcited populations after the pulse. Describing this recovery would require degrees of freedom beyond those included in the cluster calculation.

At lower energies, the pump broadens the plasmon peak (Fig.~\ref{fig_plasmon}). In the simulation, spectral weight near zero energy spreads to higher energies, qualitatively resembling the measured broadening, although the cluster lacks the long-range interactions needed to describe the plasmon itself. By resolving local \gls*{CT} excitons alongside this collective charge response, \gls*{trRIXS} connects light-induced changes in microscopic electronic structure to the dynamics of an interacting material. Our results identify Cu--O level modification as a microscopic route for extending optical Hamiltonian engineering to strongly correlated materials.

Because the \gls*{CT} energy governs magnetic superexchange and is widely considered central to high-temperature superconductivity \cite{weber2012scaling, rybicki2016perspective, omahony2022on}, its optical manipulation opens a path to engineering these properties on ultrafast timescales. Notably, 800~nm excitation has been reported to induce superconducting-like optical signatures in a stripe-ordered cuprate in less than 1~ps \cite{nicoletti2014optically}, including signatures of coherent interlayer transport reminiscent of those induced by mid-infrared excitation \cite{fausti2011lightinduced}. In the current case, the hardening of the \gls*{CT} energy would, in equilibrium, suppress superconductivity. Whether other types of photoexcitation can soften the exciton and how such softening might contribute to light-induced superconducting-like responses are open questions that \gls*{trRIXS}, with its direct access to local, orbitally resolved spectroscopy and dynamics, is well placed to address.

\section*{Methods}
\subsection*{\label{sec:synthesis}Sample synthesis}
For film synthesis, we used the \gls*{ALL-MBE} technique \cite{bozovic2001atomiclayer}, as in several prior equilibrium \gls*{RIXS} studies of \LSCO{} \cite{dean2012spin, dean2013persistence}. The films were deposited on single-crystal LaSrAlO$_4$ substrates polished perpendicular to the crystallographic $[001]$ direction. The LaSrAlO$_4$ substrate has no pre-peak resonance(s) in the incident energy range used here, so the resonant x-ray signal originates from the cuprate film.  Atomic beams of La, Sr, and Cu were evaporated from thermal effusion sources (Knudsen cells) and mechanically shuttered to achieve the desired stoichiometry. The full details of the synthesis protocols, kinetic control, etc., were reported before \cite{he2023optimization}. For this study, we selected five \LSCO{} dopings, spanning the undoped, underdoped, optimally doped, and overdoped regions of the phase diagram with $x=0$, $x=0.08$, $x=0.15$, $x=0.25$, and $x=0.40$. During the deposition, the substrate temperature was fixed at $T_s = 650^\circ$C for the $x=0$ and $x=0.08$ films, $T_s = 630^\circ$C for the $x=0.15$ and $x=0.25$ films, and $T_s = 610^\circ$C for $x=0.40$. Oxidation was achieved by using a source of pure (distilled) ozone, with the partial pressure $p(\text{O}_3) = 2\times10^{-5}$~Torr. To backfill oxygen vacancies, all five films were post-annealed in situ. The $x=0$ film was annealed at $T_s = 630^\circ$C and $p(\text{O}_3) = 1\times10^{-4}$~Torr for 1 hour, then under high vacuum at $T_s = 300^\circ$C for thirty minutes to remove interstitial oxygen \cite{he2023optimization}. The $x=0.08$ film was annealed at $T_s = 690^\circ$C and $p(\text{O}_3) = 1\times10^{-4}$~Torr for 10~min, then at $T_s = 620^\circ$C for 30~min, cooled in ozone to $300^\circ$C, and annealed in vacuum for 30~min. The films with $x=0.15$, $0.25$, and $0.40$ were annealed at $T_s = 630^\circ$C and $p(\text{O}_3) = 1\times10^{-4}$~Torr for 1 hour, then cooled down under the same ozone pressure. The samples were characterized using \gls*{RHEED}, \gls*{AFM}, and mutual inductance measurements as outlined in Supplementary Note 1.

\subsection*{\label{sec:RIXS}RIXS and XAS measurements}

\gls*{trRIXS} experiments were performed at the \gls*{SCS} beamline of the \gls*{EXFEL} using the \gls*{hRIXS} instrument \cite{schlappa2025the}. X-rays were delivered in pulse trains consisting of 576--577 pulses per train at a 1.1~MHz repetition rate. These trains were repeated at 10~Hz. The x-ray beam was focused to a size of $360 \times 15$~µm$^2$ (height $\times$ width, \gls*{FWHM}) on the sample, which was cooled to a stable temperature of 24~K throughout the experiment.

\Gls*{RIXS} was measured using an energy resolution of 68.4~meV.  The spectrometer was fixed at $2\Theta= 145^{\circ}$ and the sample was oriented at $\theta= 90^{\circ}$ (normal incidence) unless otherwise specified. The incident x-rays were horizontally ($\pi$) polarized parallel to the scattering plane. Spectra were measured train-resolved using the Marana-X detector, operating at 10~Hz, and were normalized by the incident x-ray intensity, which was measured by an x-ray gas monitor \cite{maltezopoulos2019operation}. The chosen scattering geometry corresponds to a momentum transfer of $(h,k,l)=(-0.093,0,1.02)$, allowing us to resolve the plasmon excitation previously reported in Ref.~\cite{shen2026observation}.

\Gls*{XAS} was measured in total fluorescence yield mode using a \gls*{MCPdet} placed at $2\Theta = 110^{\circ}$, $\sim10^{\circ}$ above the scattering plane. The incident x-ray energy was calibrated using methods consistent with Ref.~\cite{shen2022role}. Here, the pre-peak of SrTiO$_3$ is defined as 531.5\,eV and the pre-peak of \LSCO{} with $x=0.15$ is at 529.0\,eV. Some \gls*{XAS} data in the literature may be calibrated in different ways.

The 800~nm (1.55~eV) laser pump pulses were generated using a laser system developed in-house \cite{pergament2016versatile}. The pump pulses propagated near colinear to the x-rays, were vertically polarized ($y$ in the coordinate system of Fig.~\ref{fig_intro}d), and were focused to a spot size of $640 \times 210$~µm$^2$ (height $\times$ width, \gls*{FWHM}) on the sample, overfilling the x-ray spot. Pulses were delivered with the same repetition pattern as the x-rays. We defined fluence as $F=2 E_0/(\pi w_x w_y)$, where $E_0$ is the total pulse energy and $w_x$ and $w_y$ are the radii along two orthogonal directions at which the approximately Gaussian beam intensity drops to $1/e^2$ of its peak value.

The time resolution of the experiment involves the following contributions (all in terms of the \gls*{FWHM}): 40~fs from the laser pulse duration, 15~fs from the x-ray pulse duration, 100~fs from x-ray pulse stretching through the monochromator \cite{gerasimova2022the}, and 35~fs from timing jitter \cite{carley2022scs}. These contributions add in quadrature to 115~fs. Our measured data are consistent with this time resolution.

Data were collected by continuously scanning the laser delay stage and continuously monitoring the \gls*{XAS} and \gls*{RIXS} signals simultaneously. The \gls*{XAS} was used to check for and to correct timing drifts every few minutes. Pump--probe spatial overlap was checked approximately every $40$ minutes.

\subsection*{\label{sec:model}Three-band Hubbard model for \texorpdfstring{La$_{2-x}$Sr$_{x}$CuO$_{4}$}{La2-xSrxCuO4}}

The three-band Hubbard model relevant to \LSCO{}, also called the Emery model \cite{emery1987theory}, is
\begin{align}\label{eq:Hubbard}
    \mathcal{H} &= \epsilon_d \sum_{i\sigma}  n^{d\vphantom{\dagger}}_{i\sigma}
    + \epsilon_p \sum_{j \alpha \sigma}  n^{p\vphantom{\dagger}}_{j \alpha \sigma} \nonumber \\
    &+ t_{pd} \sum_{\langle i,j \rangle \alpha \sigma}   Q^\alpha_{ij} \left[d^\dagger_{i\sigma} p^{\vphantom{\dagger}}_{j\alpha\sigma} + \text{h.c.} \right]  \nonumber \\
    &+ t_{pp} \sum_{\langle j,j^\prime \rangle \alpha \alpha^\prime \sigma}  R^{\alpha\alpha^\prime}_{jj^\prime} \left[p^\dagger_{j \alpha \sigma} p^{\vphantom{\dagger}}_{j^\prime  \alpha' \sigma} + \text{h.c.}\right] \nonumber \\
    &+ U_d \sum_i  n^d_{i \uparrow}n^d_{i \downarrow}
    + U_p \sum_{j \alpha}  n^p_{j \alpha \uparrow}n^p_{j \alpha \downarrow}.
\end{align}
In hole language, $d^\dagger_{i \sigma}$ ($d^{\vphantom{\dagger}}_{i \sigma}$) creates (annihilates) a hole with spin $\sigma$ in the copper $3d_{x^2-y^2}$ orbital at site $i$ and $p^\dagger_{j\alpha \sigma}$ ($p^{\vphantom{\dagger}}_{j\alpha \sigma}$) creates (annihilates) a hole with spin $\sigma$ in the $p_\alpha$ orbital ($\alpha=x,y$) at the oxygen site $j$ adjacent to the copper site. $n^d_{i\sigma}$ and $n^p_{j\alpha\sigma}$ are the corresponding number operators for the $d$ and $p$ orbitals. As shown in Fig.~\ref{fig_intro}a, the $p_x$ orbital is included for $x$-directional neighbors and the $p_y$ orbital for $y$-directional neighbors. $t_{pd}$ and $t_{pp}$ are the magnitudes of the Cu--O and O--O hopping, respectively, with associated positive or negative phase factors of $Q^\alpha_{ij}$ and $R^{\alpha\alpha^\prime}_{jj^\prime}$. $U_d$ and $U_p$  represent the on-site Coulomb repulsion for the $d$ and $p$ orbitals, whose site energies are denoted $\epsilon_d$ and $\epsilon_p$. In the standard Zaanen--Sawatzky--Allen scheme, the \gls*{CT} energy, $\Delta$, is defined as the energy required to move a hole from a $d$ orbital to its neighboring $p$ orbital\,\cite{zaanen1987the}. In hole language, this can be implemented by choosing the site energies such that $\Delta = \epsilon_p - \epsilon_d$.

Here, we use established parameter values for \LSCO{}, namely $t_{pd}=1.13$, $t_{pp}=0.5$, $U_d=8.5$, $U_p=4.1$, and $\Delta=3.23$, all in eV. These values have yielded satisfactory fits to photoemission and x-ray spectroscopic data \cite{chen2013doping}.

\subsection*{\label{sec:RIXSmethod}Exact diagonalization simulations of trRIXS}

To compute x-ray spectroscopy involving a resonant intermediate state with a core hole, we extend Eq.~\eqref{eq:Hubbard} to incorporate the oxygen $1s$ core hole as
\begin{align}\label{eq:Hubbardcorehole}
    \mathcal{H}^\prime = \mathcal{H} + U_c \sum_{j \alpha \sigma \sigma'} n^s_{j \sigma} n^p_{j \alpha \sigma'},
\end{align}
where $n^s_{j \sigma}$ is the number operator for the $1s$ oxygen core orbital and $U_c=6$\,eV is the core-hole potential. We also define the dipole operator
\begin{equation}\label{eq:dipole}
\mathcal{D}_{\bm{q}}= \sum_{j\alpha\sigma}e^{-i\bm{q}\cdot \bm{r}_j}\left[  p^{\vphantom{\dagger}}_{j\alpha\sigma} s^{\dagger}_{j\sigma} + \text{h.c.}\right],
\end{equation}
which creates a $1s$ core hole ($s^{\dagger}_{j\sigma}$) and destroys a $2p$ hole ($p^{\vphantom{\dagger}}_{j\alpha\sigma}$). This depends on site location, $\bm{r}_j$, and momentum transfer $\bm{q}$. Since all measurements are performed in the same geometry and the comparison involves only relative intensities, we omit the matrix element prefactor to this operator.

The resonant energy of the \gls*{RIXS} intermediate state was tuned to match the experimentally observed value of 529\,eV and the lifetime of the intermediate state is governed by the phenomenological inverse core-hole lifetime $\Gamma=1$\,eV.

The effect of the laser field is incorporated through the Peierls substitution, i.e., $t_{pd}\rightarrow t_{pd}e^{i\mathbf{A}(t)\cdot (\mathbf{r}_j - \mathbf{r}_i)}$ and $t_{pp}\rightarrow t_{pp}e^{i\mathbf{A}(t)\cdot (\mathbf{r}_{j^\prime} - \mathbf{r}_j)}$, which depends on a pulsed oscillatory Gaussian vector potential
\begin{equation}
    \mathbf{A}(t)=  A_0  \exp\left(\frac{-t^2}{2\sigma^2}\right)\cos(\Omega t) \hat{\bm{e}}.
\end{equation}
Here, $A_0$ is the amplitude, $\sigma$ is the pulse duration, $\Omega = 1.55$~eV is the pump frequency, and $\hat{\bm{e}}=\hat y$ is the pump polarization.

The \gls*{trRIXS} cross section depends on the time evolution of the Hamiltonian under the applied vector potential as probed by the dipole operator and can be expressed as a 4-point correlation function \cite{wang2021xray}
\begin{widetext}
\begin{align}\label{eq:cross}
\mathcal{I}({q}, \omega_s, \omega_i, t) = \frac{1}{2\pi N}\!\iiiint\! dt_1\,dt_2\,dt_1'\,dt_2'\,
e^{i\omega_i (t_2 - t_1) -i\omega_s(t_2' - t_1')} \nonumber \\
\times\, g(t_1; t)\,g(t_2; t)\,l(t_1' - t_1)\,l(t_2' - t_2)
\langle \hat{\mathcal{D}}^\dagger_{{q}_i{\varepsilon}_i}(t_2)
\hat{\mathcal{D}}_{{q}_s{\varepsilon}_s}(t_2')
\hat{\mathcal{D}}^\dagger_{{q}_s{\varepsilon}_s}(t_1')
\hat{\mathcal{D}}_{{q}_i{\varepsilon}_i}(t_1)\rangle \, ,
\end{align}
\end{widetext}
where $\omega=\omega_i-\omega_s$ is the energy transfer between incident ($\omega_i$) and scattered ($\omega_s$) photons and $l(t) = e^{- \Gamma t}\theta(t)$ defines the presence of the core hole, with inverse lifetime $\Gamma$. $\theta(t)$ is the Heaviside step function.

The strong core-hole potential in \gls*{RIXS} means that the low-energy excitations seen at resonance tend to have rather local character and minimal dispersion, which supports and motivates the widespread cluster-based interpretation of \gls*{RIXS} measurements \cite{mitrano2024exploring}. Our \gls*{ED} simulations are performed for a four-site cluster as a balance between experimental correspondence and limitation of Hilbert space dimension. Such a cluster can host a doping of $x=0.5$, which is an adequate approximation to our overdoped $x=0.40$ sample. Because the cluster accommodates only discrete hole concentrations, it cannot address the doping dependence of the transient response, and we restrict the comparison to the overdoped sample. Similar or smaller clusters have been established as sufficient for \gls*{RIXS} in prior works \cite{okada2002copperrelated, chen2013doping, shen2022role}.

Our calculations of the ground state are performed using the parallel Arnoldi method with Paradeisos acceleration \cite{jia2018paradeisos} and the multi-shifted bi-conjugate gradient method \cite{sharma2025accelerating}. The time evolution of the wavefunction in the presence of a laser field is done through the Krylov subspace technique \cite{manmana2007strongly}.

\subsection*{\label{sec:Floquet_direct}Many-body Floquet simulations of RIXS}

To test the Floquet interpretation, we evaluate the \gls*{RIXS} peak shift using the full many-body Floquet Hamiltonian
\begin{equation}\label{eq:FloquetHam}
    \mathcal{H}_F=\sum_{m,n}(\mathcal{H}_{m-n}-m\Omega\delta_{mn})\ket{m}\bra{n}\,.
\end{equation}
Here $\mathcal{H}_m$ is the $m$th Fourier harmonic of the Hamiltonian of Eq.~\eqref{eq:Hubbard} under a continuous drive $A_y(t)=A_{0y}\cos\Omega t$, which approximates the pump near the center of the pulse, and $\ket{m}$ denotes the Fourier sector with time dependence $e^{-im\Omega t}$ (Supplementary Note 5). Limited by the many-body Hilbert-space dimension accessible to \gls*{ED}, we retain the nine Fourier sectors $m,n=-4,\ldots,4$, i.e., a sector cutoff $M=4$. We select the initial state of the \gls*{RIXS} process with reference to $\ket{\mathrm{GS}}\otimes\ket{0}$, where $\ket{\mathrm{GS}}$ is the equilibrium electronic ground state with energy $E_{\mathrm{GS}}$ and $\ket{0}$ denotes the central Fourier sector. At each field amplitude, we recompute the Floquet eigenstates through
\begin{equation}\label{eq:Floquet_initial_state}
    \mathcal{H}_F\ket{u_i}=\varepsilon_i\ket{u_i},
    \qquad \ket{u_i}=\sum_{n=-M}^{M}\ket{u_{in}}\otimes\ket{n},
\end{equation}
and, under an adiabatic approximation, select as the initial state the eigenstate with the largest overlap with this reference.

We insert $\mathcal{H}_F$ and this initial state into the \gls*{RIXS} Kramers--Heisenberg formula to calculate the cross section $I(\mathbf{q},\omega,\omega_{\rm i})$. In doing so, the core-hole Hamiltonian $\mathcal{H}'$ of Eq.~\eqref{eq:Hubbardcorehole} is replaced by its Floquet counterpart $\mathcal{H}'_F$, and the dipole operator of Eq.~\eqref{eq:dipole} acts within each Fourier sector.

The \gls*{CT} peak shifts extracted from the spectra calculated at various pump fluences, relative to the equilibrium spectrum, are shown in Fig.~\ref{fig_theory}d. These many-body Floquet results closely reproduce the dynamical \gls*{trRIXS} simulations (blue), consistent with the simulated peak shift being a Floquet dressing effect. The effective Hamiltonian obtained from a simple second-order expansion, which yields renormalized site energies, hopping and interaction strengths that are inserted into the Kramers--Heisenberg formula, accounts for about 70\% of this energy shift (Supplementary Note 5). Thus, although higher-order many-body effects are not negligible, the experimentally observed hardening is primarily a consequence of the Floquet engineering of the underlying parameters.

\section*{Data availability}
Data recorded for the experiment at the European XFEL are available at doi:10.22003/XFEL.EU-DATA-006892-00. The \gls*{RIXS} data generated in this study have been deposited in the Zenodo database.

\vspace{1.3\baselineskip}
\section*{Code availability}
The code used in this study is available from the authors upon reasonable request.

\section*{References}
\bibliographystyle{naturemag}
\bibliography{refs}

\begin{thebibliography}{10}
\expandafter\ifx\csname url\endcsname\relax
  \def\url#1{\texttt{#1}}\fi
\expandafter\ifx\csname urlprefix\endcsname\relax\def\urlprefix{URL }\fi
\providecommand{\bibinfo}[2]{#2}
\providecommand{\eprint}[2][]{\url{#2}}

\bibitem{giannetti2016ultrafast}
\bibinfo{author}{Giannetti, C.} \emph{et~al.}
\newblock \bibinfo{title}{Ultrafast optical spectroscopy of strongly correlated
  materials and high-temperature superconductors: a non-equilibrium approach}.
\newblock \emph{\bibinfo{journal}{Advances in Physics}}
  \textbf{\bibinfo{volume}{65}}, \bibinfo{pages}{58--238}
  (\bibinfo{year}{2016}).

\bibitem{delatorre2021colloquium}
\bibinfo{author}{de~la Torre, A.} \emph{et~al.}
\newblock \bibinfo{title}{Colloquium: Nonthermal pathways to ultrafast control
  in quantum materials}.
\newblock \emph{\bibinfo{journal}{Rev. Mod. Phys.}}
  \textbf{\bibinfo{volume}{93}}, \bibinfo{pages}{041002}
  (\bibinfo{year}{2021}).

\bibitem{zong2023emerging}
\bibinfo{author}{Zong, A.}, \bibinfo{author}{Nebgen, B.~R.},
  \bibinfo{author}{Lin, S.-C.}, \bibinfo{author}{Spies, J.~A.} \&
  \bibinfo{author}{Zuerch, M.}
\newblock \bibinfo{title}{Emerging ultrafast techniques for studying quantum
  materials}.
\newblock \emph{\bibinfo{journal}{Nature Reviews Materials}}
  \textbf{\bibinfo{volume}{8}}, \bibinfo{pages}{224--240}
  (\bibinfo{year}{2023}).

\bibitem{xu2025timedomain}
\bibinfo{author}{Xu, C.} \& \bibinfo{author}{Zong, A.}
\newblock \bibinfo{title}{Time-domain study of coupled collective excitations
  in quantum materials}.
\newblock \emph{\bibinfo{journal}{npj Quantum Materials}}
  \textbf{\bibinfo{volume}{10}}, \bibinfo{pages}{21} (\bibinfo{year}{2025}).

\bibitem{oka2019floquet}
\bibinfo{author}{Oka, T.} \& \bibinfo{author}{Kitamura, S.}
\newblock \bibinfo{title}{{Floquet} engineering of quantum materials}.
\newblock \emph{\bibinfo{journal}{Annual Review of Condensed Matter Physics}}
  \textbf{\bibinfo{volume}{10}}, \bibinfo{pages}{387--408}
  (\bibinfo{year}{2019}).

\bibitem{boschini2024timeresolved}
\bibinfo{author}{Boschini, F.}, \bibinfo{author}{Zonno, M.} \&
  \bibinfo{author}{Damascelli, A.}
\newblock \bibinfo{title}{Time-resolved {ARPES} studies of quantum materials}.
\newblock \emph{\bibinfo{journal}{Rev. Mod. Phys.}}
  \textbf{\bibinfo{volume}{96}}, \bibinfo{pages}{015003}
  (\bibinfo{year}{2024}).

\bibitem{wang2013observation}
\bibinfo{author}{Wang, Y.~H.}, \bibinfo{author}{Steinberg, H.},
  \bibinfo{author}{Jarillo-Herrero, P.} \& \bibinfo{author}{Gedik, N.}
\newblock \bibinfo{title}{Observation of {Floquet-Bloch} states on the surface
  of a topological insulator}.
\newblock \emph{\bibinfo{journal}{Science}} \textbf{\bibinfo{volume}{342}},
  \bibinfo{pages}{453--457} (\bibinfo{year}{2013}).

\bibitem{ito2023buildup}
\bibinfo{author}{Ito, S.} \emph{et~al.}
\newblock \bibinfo{title}{Build-up and dephasing of {Floquet--Bloch} bands on
  subcycle timescales}.
\newblock \emph{\bibinfo{journal}{Nature}} \textbf{\bibinfo{volume}{616}},
  \bibinfo{pages}{696--701} (\bibinfo{year}{2023}).

\bibitem{merboldt2025observation}
\bibinfo{author}{Merboldt, M.} \emph{et~al.}
\newblock \bibinfo{title}{Observation of {Floquet} states in graphene}.
\newblock \emph{\bibinfo{journal}{Nature Physics}}
  \textbf{\bibinfo{volume}{21}}, \bibinfo{pages}{1093--1099}
  (\bibinfo{year}{2025}).

\bibitem{choi2025observation}
\bibinfo{author}{Choi, D.} \emph{et~al.}
\newblock \bibinfo{title}{Observation of {Floquet--Bloch} states in monolayer
  graphene}.
\newblock \emph{\bibinfo{journal}{Nature Physics}}
  \textbf{\bibinfo{volume}{21}}, \bibinfo{pages}{1100--1105}
  (\bibinfo{year}{2025}).

\bibitem{Lesko2026optical}
\bibinfo{author}{Lesko, D. M.~B.} \emph{et~al.}
\newblock \bibinfo{title}{Optical control of electrons in a {Floquet}
  topological insulator}.
\newblock \emph{\bibinfo{journal}{Nature Physics}}
  \textbf{\bibinfo{volume}{22}}, \bibinfo{pages}{1607--1614}
  (\bibinfo{year}{2026}).

\bibitem{zhang1988effective}
\bibinfo{author}{Zhang, F.~C.} \& \bibinfo{author}{Rice, T.~M.}
\newblock \bibinfo{title}{Effective {Hamiltonian} for the superconducting {Cu}
  oxides}.
\newblock \emph{\bibinfo{journal}{Physical Review B}}
  \textbf{\bibinfo{volume}{37}}, \bibinfo{pages}{3759--3761}
  (\bibinfo{year}{1988}).

\bibitem{chen1992outofplane}
\bibinfo{author}{Chen, C.~T.} \emph{et~al.}
\newblock \bibinfo{title}{Out-of-plane orbital characters of intrinsic and
  doped holes in
  {La\textsubscript{2-x}Sr\textsubscript{x}CuO\textsubscript{4}}}.
\newblock \emph{\bibinfo{journal}{Physical Review Letters}}
  \textbf{\bibinfo{volume}{68}}, \bibinfo{pages}{2543--2546}
  (\bibinfo{year}{1992}).

\bibitem{murakami2025photoinduced}
\bibinfo{author}{Murakami, Y.}, \bibinfo{author}{Gole{\ifmmode \check{z}\else
  \v{z}\fi{}}, D.}, \bibinfo{author}{Eckstein, M.} \& \bibinfo{author}{Werner,
  P.}
\newblock \bibinfo{title}{Photoinduced nonequilibrium states in {Mott}
  insulators}.
\newblock \emph{\bibinfo{journal}{Rev. Mod. Phys.}}
  \textbf{\bibinfo{volume}{97}}, \bibinfo{pages}{035001}
  (\bibinfo{year}{2025}).

\bibitem{fausti2011lightinduced}
\bibinfo{author}{Fausti, D.} \emph{et~al.}
\newblock \bibinfo{title}{Light-induced superconductivity in a stripe-ordered
  cuprate}.
\newblock \emph{\bibinfo{journal}{Science}} \textbf{\bibinfo{volume}{331}},
  \bibinfo{pages}{189--191} (\bibinfo{year}{2011}).

\bibitem{forst2014melting}
\bibinfo{author}{F{\"o}rst, M.} \emph{et~al.}
\newblock \bibinfo{title}{Melting of charge stripes in vibrationally driven
  {La\textsubscript{1.875}Ba\textsubscript{0.125}CuO\textsubscript{4}}:
  Assessing the respective roles of electronic and lattice order in frustrated
  superconductors}.
\newblock \emph{\bibinfo{journal}{Phys. Rev. Lett.}}
  \textbf{\bibinfo{volume}{112}}, \bibinfo{pages}{157002}
  (\bibinfo{year}{2014}).

\bibitem{padma2025symmetryprotected}
\bibinfo{author}{Padma, H.} \emph{et~al.}
\newblock \bibinfo{title}{Symmetry-protected electronic metastability in an
  optically driven cuprate ladder}.
\newblock \emph{\bibinfo{journal}{Nature Materials}}
  \textbf{\bibinfo{volume}{24}}, \bibinfo{pages}{1584--1591}
  (\bibinfo{year}{2025}).

\bibitem{weber2012scaling}
\bibinfo{author}{Weber, C.}, \bibinfo{author}{Yee, C.}, \bibinfo{author}{Haule,
  K.} \& \bibinfo{author}{Kotliar, G.}
\newblock \bibinfo{title}{Scaling of the transition temperature of hole-doped
  cuprate superconductors with the charge-transfer energy}.
\newblock \emph{\bibinfo{journal}{Europhysics Letters}}
  \textbf{\bibinfo{volume}{100}}, \bibinfo{pages}{37001}
  (\bibinfo{year}{2012}).

\bibitem{rybicki2016perspective}
\bibinfo{author}{Rybicki, D.}, \bibinfo{author}{Jurkutat, M.},
  \bibinfo{author}{Reichardt, S.}, \bibinfo{author}{Kapusta, C.} \&
  \bibinfo{author}{Haase, J.}
\newblock \bibinfo{title}{Perspective on the phase diagram of cuprate
  high-temperature superconductors}.
\newblock \emph{\bibinfo{journal}{Nature Communications}}
  \textbf{\bibinfo{volume}{7}}, \bibinfo{pages}{11413} (\bibinfo{year}{2016}).

\bibitem{omahony2022on}
\bibinfo{author}{O’Mahony, S.~M.} \emph{et~al.}
\newblock \bibinfo{title}{On the electron pairing mechanism of copper-oxide
  high temperature superconductivity}.
\newblock \emph{\bibinfo{journal}{Proceedings of the National Academy of
  Sciences}} \textbf{\bibinfo{volume}{119}}, \bibinfo{pages}{e2207449119}
  (\bibinfo{year}{2022}).
\newblock \url{https://www.pnas.org/doi/pdf/10.1073/pnas.2207449119}.

\bibitem{ament2011resonant}
\bibinfo{author}{Ament, L. J.~P.}, \bibinfo{author}{van Veenendaal, M.},
  \bibinfo{author}{Devereaux, T.~P.}, \bibinfo{author}{Hill, J.~P.} \&
  \bibinfo{author}{van~den Brink, J.}
\newblock \bibinfo{title}{Resonant inelastic x-ray scattering studies of
  elementary excitations}.
\newblock \emph{\bibinfo{journal}{Reviews of Modern Physics}}
  \textbf{\bibinfo{volume}{83}}, \bibinfo{pages}{705--767}
  (\bibinfo{year}{2011}).

\bibitem{mitrano2024exploring}
\bibinfo{author}{Mitrano, M.}, \bibinfo{author}{Johnston, S.},
  \bibinfo{author}{Kim, Y.-J.} \& \bibinfo{author}{Dean, M. P.~M.}
\newblock \bibinfo{title}{Exploring quantum materials with resonant inelastic
  x-ray scattering}.
\newblock \emph{\bibinfo{journal}{Phys. Rev. X}} \textbf{\bibinfo{volume}{14}},
  \bibinfo{pages}{040501} (\bibinfo{year}{2024}).

\bibitem{zaanen1985band}
\bibinfo{author}{Zaanen, J.}, \bibinfo{author}{Sawatzky, G.~A.} \&
  \bibinfo{author}{Allen, J.~W.}
\newblock \bibinfo{title}{Band gaps and electronic structure of
  transition-metal compounds}.
\newblock \emph{\bibinfo{journal}{Physical Review Letters}}
  \textbf{\bibinfo{volume}{55}}, \bibinfo{pages}{418--421}
  (\bibinfo{year}{1985}).

\bibitem{zaanen1987the}
\bibinfo{author}{Zaanen, J.} \& \bibinfo{author}{Sawatzky, G.~A.}
\newblock \bibinfo{title}{The electronic structure and superexchange
  interactions in transition-metal compounds}.
\newblock \emph{\bibinfo{journal}{Canadian Journal of Physics}}
  \textbf{\bibinfo{volume}{65}}, \bibinfo{pages}{1262--1271}
  (\bibinfo{year}{1987}).

\bibitem{harada2002unique}
\bibinfo{author}{Harada, Y.} \emph{et~al.}
\newblock \bibinfo{title}{Unique identification of {Zhang-Rice} singlet
  excitation in {${\mathrm{Sr}}_{2}{\mathrm{CuO}}_{2}{\mathrm{Cl}}_{2}$}
  mediated by the {O} $1s$ core hole: Symmetry-selective resonant soft x-ray
  {Raman} scattering study}.
\newblock \emph{\bibinfo{journal}{Physical Review B}}
  \textbf{\bibinfo{volume}{66}}, \bibinfo{pages}{165104}
  (\bibinfo{year}{2002}).

\bibitem{okada2002copperrelated}
\bibinfo{author}{Okada, K.} \& \bibinfo{author}{Kotani, A.}
\newblock \bibinfo{title}{Copper-related information from the oxygen $1s$
  resonant x-ray emission in low-dimensional cuprates}.
\newblock \emph{\bibinfo{journal}{Physical Review B}}
  \textbf{\bibinfo{volume}{65}}, \bibinfo{pages}{144530}
  (\bibinfo{year}{2002}).

\bibitem{matsubayashi2023numerical}
\bibinfo{author}{Matsubayashi, Y.} \& \bibinfo{author}{Ishihara, S.}
\newblock \bibinfo{title}{Numerical study of resonant inelastic x-ray
  scattering at the oxygen {$K$} edge in insulating cuprates}.
\newblock \emph{\bibinfo{journal}{Phys. Rev. B}}
  \textbf{\bibinfo{volume}{107}}, \bibinfo{pages}{075121}
  (\bibinfo{year}{2023}).

\bibitem{shen2022role}
\bibinfo{author}{Shen, Y.} \emph{et~al.}
\newblock \bibinfo{title}{Role of oxygen states in the low valence nickelate
  {La\textsubscript{4}Ni\textsubscript{3}O\textsubscript{8}}}.
\newblock \emph{\bibinfo{journal}{Physical Review X}}
  \textbf{\bibinfo{volume}{12}}, \bibinfo{pages}{011055}
  (\bibinfo{year}{2022}).

\bibitem{dean2016ultrafast}
\bibinfo{author}{Dean, M. P.~M.} \emph{et~al.}
\newblock \bibinfo{title}{Ultrafast energy-and momentum-resolved dynamics of
  magnetic correlations in the photo-doped {Mott} insulator {Sr$_2$IrO$_4$}}.
\newblock \emph{\bibinfo{journal}{Nat. Mater.}} \textbf{\bibinfo{volume}{15}},
  \bibinfo{pages}{601--605} (\bibinfo{year}{2016}).

\bibitem{merzoni2025photogenerated}
\bibinfo{author}{Merzoni, G.} \emph{et~al.}
\newblock \bibinfo{title}{Photo-generated charge-transfer excitons in {NiO}
  revealed by ultrafast time-resolved resonant inelastic x-ray scattering}
  (\bibinfo{year}{2025}).
\newblock \eprint{arXiv:2504.16653}.

\bibitem{jost2026collective}
\bibinfo{author}{Jost, D.} \emph{et~al.}
\newblock \bibinfo{title}{Collective magnetic excitations in a photoexcited
  electron-doped cuprate superconductor}.
\newblock \emph{\bibinfo{journal}{Phys. Rev. Lett.}}
  \textbf{\bibinfo{volume}{137}}, \bibinfo{pages}{096502}
  (\bibinfo{year}{2026}).

\bibitem{uchida1991optical}
\bibinfo{author}{Uchida, S.} \emph{et~al.}
\newblock \bibinfo{title}{Optical spectra of
  {La\textsubscript{2-x}Sr\textsubscript{x}CuO\textsubscript{4+$\delta$}}:
  Effect of carrier doping on the electronic structure of the
  {CuO\textsubscript{2}} plane}.
\newblock \emph{\bibinfo{journal}{Phys. Rev. B}} \textbf{\bibinfo{volume}{43}},
  \bibinfo{pages}{7942--7954} (\bibinfo{year}{1991}).

\bibitem{chen1991electronic}
\bibinfo{author}{Chen, C.~T.} \emph{et~al.}
\newblock \bibinfo{title}{Electronic states in
  {La\textsubscript{2-x}Sr\textsubscript{x}CuO\textsubscript{4+$\delta$}}
  probed by soft-x-ray absorption}.
\newblock \emph{\bibinfo{journal}{Physical Review Letters}}
  \textbf{\bibinfo{volume}{66}}, \bibinfo{pages}{104--107}
  (\bibinfo{year}{1991}).

\bibitem{chen2013doping}
\bibinfo{author}{Chen, C.~C.} \emph{et~al.}
\newblock \bibinfo{title}{Doping evolution of the oxygen {$K$}-edge x-ray
  absorption spectra of cuprate superconductors using a three-orbital {Hubbard}
  model}.
\newblock \emph{\bibinfo{journal}{Physical Review B}}
  \textbf{\bibinfo{volume}{87}}, \bibinfo{pages}{165144}
  (\bibinfo{year}{2013}).

\bibitem{brookes2015stability}
\bibinfo{author}{Brookes, N.~B.} \emph{et~al.}
\newblock \bibinfo{title}{Stability of the {Zhang}-{Rice} singlet with doping
  in lanthanum strontium copper oxide across the superconducting dome and
  above}.
\newblock \emph{\bibinfo{journal}{Physical Review Letters}}
  \textbf{\bibinfo{volume}{115}}, \bibinfo{pages}{027002}
  (\bibinfo{year}{2015}).

\bibitem{baykusheva2022ultrafast}
\bibinfo{author}{Baykusheva, D.~R.} \emph{et~al.}
\newblock \bibinfo{title}{Ultrafast renormalization of the on-site {Coulomb}
  repulsion in a cuprate superconductor}.
\newblock \emph{\bibinfo{journal}{Physical Review X}}
  \textbf{\bibinfo{volume}{12}}, \bibinfo{pages}{011013}
  (\bibinfo{year}{2022}).

\bibitem{frati2020oxygen}
\bibinfo{author}{Frati, F.}, \bibinfo{author}{Hunault, M. O. J.~Y.} \&
  \bibinfo{author}{de~Groot, F. M.~F.}
\newblock \bibinfo{title}{Oxygen {$K$}-edge x-ray absorption spectra}.
\newblock \emph{\bibinfo{journal}{Chemical Reviews}}
  \textbf{\bibinfo{volume}{120}}, \bibinfo{pages}{4056--4110}
  (\bibinfo{year}{2020}).

\bibitem{nag2020detection}
\bibinfo{author}{Nag, A.} \emph{et~al.}
\newblock \bibinfo{title}{Detection of acoustic plasmons in hole-doped
  lanthanum and bismuth cuprate superconductors using resonant inelastic x-ray
  scattering}.
\newblock \emph{\bibinfo{journal}{Physical Review Letters}}
  \textbf{\bibinfo{volume}{125}}, \bibinfo{pages}{257002}
  (\bibinfo{year}{2020}).

\bibitem{hepting2023evolution}
\bibinfo{author}{Hepting, M.} \emph{et~al.}
\newblock \bibinfo{title}{Evolution of plasmon excitations across the phase
  diagram of the cuprate superconductor
  {La\textsubscript{2-x}Sr\textsubscript{x}CuO\textsubscript{4}}}.
\newblock \emph{\bibinfo{journal}{Phys. Rev. B}}
  \textbf{\bibinfo{volume}{107}}, \bibinfo{pages}{214516}
  (\bibinfo{year}{2023}).

\bibitem{shen2026observation}
\bibinfo{author}{Shen, Y.} \emph{et~al.}
\newblock \bibinfo{title}{Observation of correlated plasmons in low-valence
  nickelates}.
\newblock \emph{\bibinfo{journal}{Phys. Rev. X}} \textbf{\bibinfo{volume}{16}},
  \bibinfo{pages}{031031} (\bibinfo{year}{2026}).

\bibitem{golez2015dynamics}
\bibinfo{author}{Gole{\ifmmode \check{z}\else \v{z}\fi{}}, D.},
  \bibinfo{author}{Eckstein, M.} \& \bibinfo{author}{Werner, P.}
\newblock \bibinfo{title}{Dynamics of screening in photodoped {Mott}
  insulators}.
\newblock \emph{\bibinfo{journal}{Phys. Rev. B}} \textbf{\bibinfo{volume}{92}},
  \bibinfo{pages}{195123} (\bibinfo{year}{2015}).

\bibitem{tancognedejean2018ultrafast}
\bibinfo{author}{Tancogne-Dejean, N.}, \bibinfo{author}{Sentef, M.~A.} \&
  \bibinfo{author}{Rubio, A.}
\newblock \bibinfo{title}{Ultrafast modification of {Hubbard $U$} in a strongly
  correlated material: Ab initio high-harmonic generation in {NiO}}.
\newblock \emph{\bibinfo{journal}{Phys. Rev. Lett.}}
  \textbf{\bibinfo{volume}{121}}, \bibinfo{pages}{097402}
  (\bibinfo{year}{2018}).

\bibitem{shan2021giant}
\bibinfo{author}{Shan, J.-Y.} \emph{et~al.}
\newblock \bibinfo{title}{Giant modulation of optical nonlinearity by {Floquet}
  engineering}.
\newblock \emph{\bibinfo{journal}{Nature}} \textbf{\bibinfo{volume}{600}},
  \bibinfo{pages}{235--239} (\bibinfo{year}{2021}).

\bibitem{eckardt2015highfrequency}
\bibinfo{author}{Eckardt, A.} \& \bibinfo{author}{Anisimovas, E.}
\newblock \bibinfo{title}{High-frequency approximation for periodically driven
  quantum systems from a {Floquet}-space perspective}.
\newblock \emph{\bibinfo{journal}{New Journal of Physics}}
  \textbf{\bibinfo{volume}{17}}, \bibinfo{pages}{093039}
  (\bibinfo{year}{2015}).

\bibitem{nicoletti2014optically}
\bibinfo{author}{Nicoletti, D.} \emph{et~al.}
\newblock \bibinfo{title}{Optically induced superconductivity in striped
  {La\textsubscript{2-x}Ba\textsubscript{x}CuO\textsubscript{4}} by
  polarization-selective excitation in the near infrared}.
\newblock \emph{\bibinfo{journal}{Phys. Rev. B}} \textbf{\bibinfo{volume}{90}},
  \bibinfo{pages}{100503} (\bibinfo{year}{2014}).

\bibitem{bozovic2001atomiclayer}
\bibinfo{author}{Bozovic, I.}
\newblock \bibinfo{title}{Atomic-layer engineering of superconducting oxides:
  yesterday, today, tomorrow}.
\newblock \emph{\bibinfo{journal}{IEEE Transactions on Applied
  Superconductivity}} \textbf{\bibinfo{volume}{11}},
  \bibinfo{pages}{2686--2695} (\bibinfo{year}{2001}).

\bibitem{dean2012spin}
\bibinfo{author}{Dean, M.} \emph{et~al.}
\newblock \bibinfo{title}{Spin excitations in a single {La$_2$CuO$_4$ layer}}.
\newblock \emph{\bibinfo{journal}{Nature Materials}}
  \textbf{\bibinfo{volume}{11}}, \bibinfo{pages}{850--854}
  (\bibinfo{year}{2012}).

\bibitem{dean2013persistence}
\bibinfo{author}{Dean, M.} \emph{et~al.}
\newblock \bibinfo{title}{Persistence of magnetic excitations in
  {La\textsubscript{2-x}Sr\textsubscript{x}CuO\textsubscript{4}} from the
  undoped insulator to the heavily overdoped non-superconducting metal}.
\newblock \emph{\bibinfo{journal}{Nature Materials}}
  \textbf{\bibinfo{volume}{12}}, \bibinfo{pages}{1019--1023}
  (\bibinfo{year}{2013}).

\bibitem{he2023optimization}
\bibinfo{author}{He, X.}, \bibinfo{author}{Xu, X.}, \bibinfo{author}{Shi, X.}
  \& \bibinfo{author}{Božović, I.}
\newblock \bibinfo{title}{Optimization of
  {La\textsubscript{2-x}Sr\textsubscript{x}CuO\textsubscript{4}} single crystal
  film growth via molecular beam epitaxy}.
\newblock \emph{\bibinfo{journal}{Condensed Matter}}
  \textbf{\bibinfo{volume}{8}} (\bibinfo{year}{2023}).

\bibitem{schlappa2025the}
\bibinfo{author}{Schlappa, J.} \emph{et~al.}
\newblock \bibinfo{title}{{The Heisenberg-RIXS instrument at the European
  XFEL}}.
\newblock \emph{\bibinfo{journal}{Journal of Synchrotron Radiation}}
  \textbf{\bibinfo{volume}{32}}, \bibinfo{pages}{29--45}
  (\bibinfo{year}{2025}).

\bibitem{maltezopoulos2019operation}
\bibinfo{author}{Maltezopoulos, T.} \emph{et~al.}
\newblock \bibinfo{title}{{Operation of X-ray gas monitors at the European
  XFEL}}.
\newblock \emph{\bibinfo{journal}{Journal of Synchrotron Radiation}}
  \textbf{\bibinfo{volume}{26}}, \bibinfo{pages}{1045--1051}
  (\bibinfo{year}{2019}).

\bibitem{pergament2016versatile}
\bibinfo{author}{Pergament, M.} \emph{et~al.}
\newblock \bibinfo{title}{Versatile optical laser system for experiments at the
  {European} {X-ray} free-electron laser facility}.
\newblock \emph{\bibinfo{journal}{Opt. Express}} \textbf{\bibinfo{volume}{24}},
  \bibinfo{pages}{29349--29359} (\bibinfo{year}{2016}).

\bibitem{gerasimova2022the}
\bibinfo{author}{Gerasimova, N.} \emph{et~al.}
\newblock \bibinfo{title}{{The soft X-ray monochromator at the {SASE3} beamline
  of the {European XFEL}: from design to operation}}.
\newblock \emph{\bibinfo{journal}{Journal of Synchrotron Radiation}}
  \textbf{\bibinfo{volume}{29}}, \bibinfo{pages}{1299--1308}
  (\bibinfo{year}{2022}).

\bibitem{carley2022scs}
\bibinfo{author}{{Carley, Robert and Van Kuiken, Benjamin and Le Guyader, Loic
  and Mercurio, Giuseppe and Scherz, Andreas}}.
\newblock \bibinfo{title}{{SCS} instrument review report}.
\newblock \bibinfo{type}{Tech. Rep.}, \bibinfo{institution}{European X-Ray
  Free-Electron Laser Facility GmbH} (\bibinfo{year}{2022}).
\newblock \urlprefix\url{https://xfel.tind.io/record/3051?v=pdf}.

\bibitem{emery1987theory}
\bibinfo{author}{Emery, V.~J.}
\newblock \bibinfo{title}{Theory of high-${T}_{\mathrm{c}}$ superconductivity
  in oxides}.
\newblock \emph{\bibinfo{journal}{Phys. Rev. Lett.}}
  \textbf{\bibinfo{volume}{58}}, \bibinfo{pages}{2794--2797}
  (\bibinfo{year}{1987}).

\bibitem{wang2021xray}
\bibinfo{author}{Wang, Y.}, \bibinfo{author}{Chen, Y.},
  \bibinfo{author}{Devereaux, T.~P.}, \bibinfo{author}{Moritz, B.} \&
  \bibinfo{author}{Mitrano, M.}
\newblock \bibinfo{title}{X-ray scattering from light-driven spin fluctuations
  in a doped {Mott} insulator}.
\newblock \emph{\bibinfo{journal}{Communications Physics}}
  \textbf{\bibinfo{volume}{4}}, \bibinfo{pages}{212} (\bibinfo{year}{2021}).

\bibitem{jia2018paradeisos}
\bibinfo{author}{Jia, C.}, \bibinfo{author}{Wang, Y.}, \bibinfo{author}{Mendl,
  C.}, \bibinfo{author}{Moritz, B.} \& \bibinfo{author}{Devereaux, T.}
\newblock \bibinfo{title}{Paradeisos: A perfect hashing algorithm for many-body
  eigenvalue problems}.
\newblock \emph{\bibinfo{journal}{Computer Physics Communications}}
  \textbf{\bibinfo{volume}{224}}, \bibinfo{pages}{81--89}
  (\bibinfo{year}{2018}).

\bibitem{sharma2025accelerating}
\bibinfo{author}{Sharma, P.}, \bibinfo{author}{Xu, L.}, \bibinfo{author}{Xue,
  F.} \& \bibinfo{author}{Wang, Y.}
\newblock \bibinfo{title}{Accelerating resonant spectroscopy simulations using
  multishifted biconjugate gradient}.
\newblock \emph{\bibinfo{journal}{Physical Review B}}
  \textbf{\bibinfo{volume}{112}}, \bibinfo{pages}{115113}
  (\bibinfo{year}{2025}).

\bibitem{manmana2007strongly}
\bibinfo{author}{Manmana, S.~R.}, \bibinfo{author}{Wessel, S.},
  \bibinfo{author}{Noack, R.~M.} \& \bibinfo{author}{Muramatsu, A.}
\newblock \bibinfo{title}{Strongly correlated fermions after a quantum quench}.
\newblock \emph{\bibinfo{journal}{Phys. Rev. Lett.}}
  \textbf{\bibinfo{volume}{98}}, \bibinfo{pages}{210405}
  (\bibinfo{year}{2007}).

\end{thebibliography}


\begin{thebibliography}{1}
\expandafter\ifx\csname url\endcsname\relax
  \def\url#1{\texttt{#1}}\fi
\expandafter\ifx\csname urlprefix\endcsname\relax\def\urlprefix{URL }\fi
\providecommand{\bibinfo}[2]{#2}
\providecommand{\eprint}[2][]{\url{#2}}

\bibitem{zhang1988effective}
\bibinfo{author}{Zhang, F.~C.} \& \bibinfo{author}{Rice, T.~M.}
\newblock \bibinfo{title}{Effective {Hamiltonian} for the superconducting {Cu}
  oxides}.
\newblock \emph{\bibinfo{journal}{Physical Review B}}
  \textbf{\bibinfo{volume}{37}}, \bibinfo{pages}{3759--3761}
  (\bibinfo{year}{1988}).

\bibitem{chen1991electronic}
\bibinfo{author}{Chen, C.~T.} \emph{et~al.}
\newblock \bibinfo{title}{Electronic states in
  {La\textsubscript{2-x}Sr\textsubscript{x}CuO\textsubscript{4+$\delta$}}
  probed by soft-x-ray absorption}.
\newblock \emph{\bibinfo{journal}{Physical Review Letters}}
  \textbf{\bibinfo{volume}{66}}, \bibinfo{pages}{104--107}
  (\bibinfo{year}{1991}).

\bibitem{chen2013doping}
\bibinfo{author}{Chen, C.~C.} \emph{et~al.}
\newblock \bibinfo{title}{Doping evolution of the oxygen {$K$}-edge x-ray
  absorption spectra of cuprate superconductors using a three-orbital {Hubbard}
  model}.
\newblock \emph{\bibinfo{journal}{Physical Review B}}
  \textbf{\bibinfo{volume}{87}}, \bibinfo{pages}{165144}
  (\bibinfo{year}{2013}).

\bibitem{brookes2015stability}
\bibinfo{author}{Brookes, N.~B.} \emph{et~al.}
\newblock \bibinfo{title}{Stability of the {Zhang}-{Rice} singlet with doping
  in lanthanum strontium copper oxide across the superconducting dome and
  above}.
\newblock \emph{\bibinfo{journal}{Physical Review Letters}}
  \textbf{\bibinfo{volume}{115}}, \bibinfo{pages}{027002}
  (\bibinfo{year}{2015}).

\bibitem{nag2020detection}
\bibinfo{author}{Nag, A.} \emph{et~al.}
\newblock \bibinfo{title}{Detection of acoustic plasmons in hole-doped
  lanthanum and bismuth cuprate superconductors using resonant inelastic x-ray
  scattering}.
\newblock \emph{\bibinfo{journal}{Physical Review Letters}}
  \textbf{\bibinfo{volume}{125}}, \bibinfo{pages}{257002}
  (\bibinfo{year}{2020}).

\bibitem{hepting2023evolution}
\bibinfo{author}{Hepting, M.} \emph{et~al.}
\newblock \bibinfo{title}{Evolution of plasmon excitations across the phase
  diagram of the cuprate superconductor
  {La\textsubscript{2-x}Sr\textsubscript{x}CuO\textsubscript{4}}}.
\newblock \emph{\bibinfo{journal}{Phys. Rev. B}}
  \textbf{\bibinfo{volume}{107}}, \bibinfo{pages}{214516}
  (\bibinfo{year}{2023}).

\bibitem{shen2026observation}
\bibinfo{author}{Shen, Y.} \emph{et~al.}
\newblock \bibinfo{title}{Observation of correlated plasmons in low-valence
  nickelates}.
\newblock \emph{\bibinfo{journal}{Phys. Rev. X}} \textbf{\bibinfo{volume}{16}},
  \bibinfo{pages}{031031} (\bibinfo{year}{2026}).

\bibitem{jost2026collective}
\bibinfo{author}{Jost, D.} \emph{et~al.}
\newblock \bibinfo{title}{Collective magnetic excitations in a photoexcited
  electron-doped cuprate superconductor}.
\newblock \emph{\bibinfo{journal}{Phys. Rev. Lett.}}
  \textbf{\bibinfo{volume}{137}}, \bibinfo{pages}{096502}
  (\bibinfo{year}{2026}).

\bibitem{eckardt2015highfrequency}
\bibinfo{author}{Eckardt, A.} \& \bibinfo{author}{Anisimovas, E.}
\newblock \bibinfo{title}{High-frequency approximation for periodically driven
  quantum systems from a {Floquet}-space perspective}.
\newblock \emph{\bibinfo{journal}{New Journal of Physics}}
  \textbf{\bibinfo{volume}{17}}, \bibinfo{pages}{093039}
  (\bibinfo{year}{2015}).

\end{thebibliography}

\section*{Acknowledgments}
Work at Brookhaven and Harvard was supported by the U.S.\ Department of Energy, Office of Science, Office of Basic Energy Sciences, under Award Number DE-SC0012704. Theoretical and numerical work (L.W., J.H., and Y.W.) was primarily supported by the U.S. Department of Energy, Office of Science, Basic Energy Sciences, under Early Career Award No.~DE-SC0024524. W.H.\ acknowledges additional support from the U.S.\ Department of Energy, Office of Science, Basic Energy Sciences, Materials Sciences and Engineering Division, under contract DE-AC02-76SF00515. Work by G.M.\ was jointly supported by Politecnico di Milano and European X-ray Free Electron Laser Facility GmbH. T.C.A.\ acknowledges funding from the Heisenberg resonant inelastic x-ray scattering (hRIXS) consortium, and support from the Initiative and Networking Fund (IVF) of the President of the Helmholtz Association in the framework of Helmholtz International Beamlines at European X-FEL. We acknowledge European XFEL in Schenefeld, Germany, for provision of X-ray free-electron laser beamtime at Scientific Instrument SCS (Spectroscopy and Coherent Scattering) under proposal numbers 6892 and 4256 and would like to thank the staff of European XFEL and DESY for their assistance.

\section*{Author contributions}
A.R., X.L., S.F.R.T., B.Z., T.K., J.S., W.H., F.G., T.C.A., S.P., G.M., B.E.V.K., L.M., N.G., R.C., Y.-P.C., G.M., J.S., A.S., V.B., M.M., and M.P.M.D. either performed or supervised the measurements. L.W., J.H., and Y.W. performed the theoretical analysis and calculations. X.H., Q.L., and I.B. prepared and characterized the samples. A.R., L.W., J.H., R.M.K., M.M., Y.W., and M.P.M.D. wrote and reviewed the manuscript with input from all co-authors.

\section*{Additional Information}
Correspondence and requests for materials should be addressed to A.R., M.M., Y.W., and M.P.M.D.

\section*{Competing financial interests}
The authors declare no competing interests.

\end{document}


\title{Supplementary Information: Light-induced manipulation of oxygen hybridization in cuprates}

\author{A. Roll\,\orcidlink{0009-0007-6140-0242}}\email[]{aroll@bnl.gov}
\affiliation{Condensed Matter Physics and Materials Science Department, Brookhaven National Laboratory, Upton, New York 11973, USA}

\author{L. Wang\,\orcidlink{0009-0004-6076-3613}}
\affiliation{Department of Chemistry, Emory University, Atlanta, Georgia 30322, USA}

\author{X. Luo\,\orcidlink{0000-0002-5471-053X}}
\affiliation{Condensed Matter Physics and Materials Science Department, Brookhaven National Laboratory, Upton, New York 11973, USA}

\author{S. F. R. TenHuisen\,\orcidlink{0000-0002-4379-7035}}
\affiliation{Department of Physics, Harvard University, Cambridge, MA, USA}
\affiliation{John A. Paulson School of Engineering and Applied Sciences, Harvard University, Cambridge, Massachusetts 02138, USA}

\author{J. Hales\,\orcidlink{0009-0009-9783-1081}}
\affiliation{Department of Chemistry, Emory University, Atlanta, Georgia 30322, USA}

\author{B. Zager\,\orcidlink{0000-0001-7436-4040}}
\author{T. Kim\,\orcidlink{0000-0002-9216-2108}}
\affiliation{National Synchrotron Light Source II, Brookhaven National Laboratory, Upton, New York 11973, USA}

\author{J. Sears\,\orcidlink{0000-0001-6524-8953}}
\affiliation{Condensed Matter Physics and Materials Science Department, Brookhaven National Laboratory, Upton, New York 11973, USA}
\author{W. He\,\orcidlink{0000-0003-3522-3899}}
\affiliation{Condensed Matter Physics and Materials Science Department, Brookhaven National Laboratory, Upton, New York 11973, USA}
\affiliation{Stanford Institute for Materials and Energy Sciences, SLAC National Accelerator Laboratory, Menlo Park, CA 94025, USA}

\author{F. Glerean\,\orcidlink{0000-0003-2499-6386}}
\author{X. He\,\orcidlink{0000-0001-6603-2388}}
\author{Q. Li\,\orcidlink{0000-0001-8891-260X}}
\author{R. M. Konik\,\orcidlink{0000-0003-1209-6890}}
\affiliation{Condensed Matter Physics and Materials Science Department, Brookhaven National Laboratory, Upton, New York 11973, USA}

\author{T. C. Asmara\,\orcidlink{0000-0002-1359-734X}}
\author{S. Parchenko\,\orcidlink{0000-0002-4320-4957}}
\affiliation{European XFEL, Holzkoppel 4, 22869 Schenefeld, Germany}
\author{G. Merzoni\,\orcidlink{0009-0005-1151-8483}}
\affiliation{Dipartimento di Fisica, Politecnico di Milano, piazza Leonardo da Vinci 32, I-20133 Milano, Italy}
\affiliation{European XFEL, Holzkoppel 4, 22869 Schenefeld, Germany}
\author{B. E. Van Kuiken\,\orcidlink{0000-0002-3650-7765}}
\affiliation{European XFEL, Holzkoppel 4, 22869 Schenefeld, Germany}

\author{L. Mercadier\,\orcidlink{0000-0003-0606-0461}}
\affiliation{European XFEL, Holzkoppel 4, 22869 Schenefeld, Germany}
\affiliation{CEA, IRFM, F-13108 Saint-Paul-lez-Durance, France}

\author{N. Gerasimova\,\orcidlink{0009-0000-0486-367X}}
\author{R. Carley\,\orcidlink{0000-0002-0015-7089}}
\author{Y.-P. Chang\,\orcidlink{0000-0002-2967-8910}}
\author{G. Mercurio\,\orcidlink{0000-0003-4221-6670}}
\author{J. Schlappa\,\orcidlink{0000-0003-3343-9119}}
\author{A. Scherz\,\orcidlink{0000-0001-8187-7178}}
\affiliation{European XFEL, Holzkoppel 4, 22869 Schenefeld, Germany}

\author{I. Bo\v{z}ovi\'{c}\,\orcidlink{0000-0001-6400-7461}}
\affiliation{Condensed Matter Physics and Materials Science Department, Brookhaven National Laboratory, Upton, New York 11973, USA}

\author{V. Bisogni\,\orcidlink{0000-0002-7399-9930}}
\affiliation{National Synchrotron Light Source II, Brookhaven National Laboratory, Upton, New York 11973, USA}

\author{M. Mitrano\,\orcidlink{0000-0002-0102-0391}}\email[]{mmitrano@g.harvard.edu}
\affiliation{Department of Physics, Harvard University, Cambridge, MA, USA}

\author{Y. Wang\,\orcidlink{0000-0003-1736-0187}}\email[]{yao.wang@emory.edu}
\affiliation{Department of Chemistry, Emory University, Atlanta, Georgia 30322, USA}
\author{M.~P.~M.~Dean\,\orcidlink{0000-0001-5139-3543}}\email[]{mdean@bnl.gov}
\affiliation{Condensed Matter Physics and Materials Science Department, Brookhaven National Laboratory, Upton, New York 11973, USA}

\date{\today}

\maketitle

\renewcommand\figurename{\textbf{Supplementary Figure}}
\renewcommand\tablename{\textbf{Supplementary Table}}
\newcommand\tlc[1]{\texorpdfstring{\lowercase{#1}}{#1}}

\section*{Supplementary Note 1: Sample characterization}

\begin{figure}
    \centering
    \includegraphics[width=\linewidth]{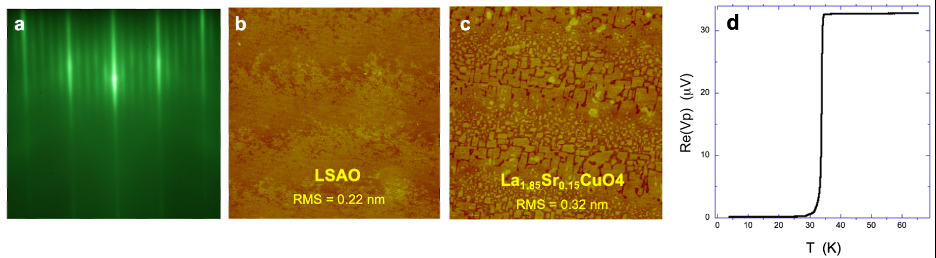}
    \caption{\textbf{Near-optimally doped \LSCO{} $x=0.15$ film.} \textbf{a}, The \gls*{RHEED} pattern recorded at the end of film growth. \textbf{b}, The \gls*{AFM} image of the surface of the bare \LSAO{} substrate. \textbf{c}, The \gls*{AFM} image of the surface of the film. \textbf{d}, The real (reactive) part of the mutual inductance signal, showing the diamagnetic Meissner screening below $T_c = 34$~K.}
    \label{fig:films16}
\end{figure}

\begin{figure}
    \centering
    \includegraphics[width=0.8\linewidth]{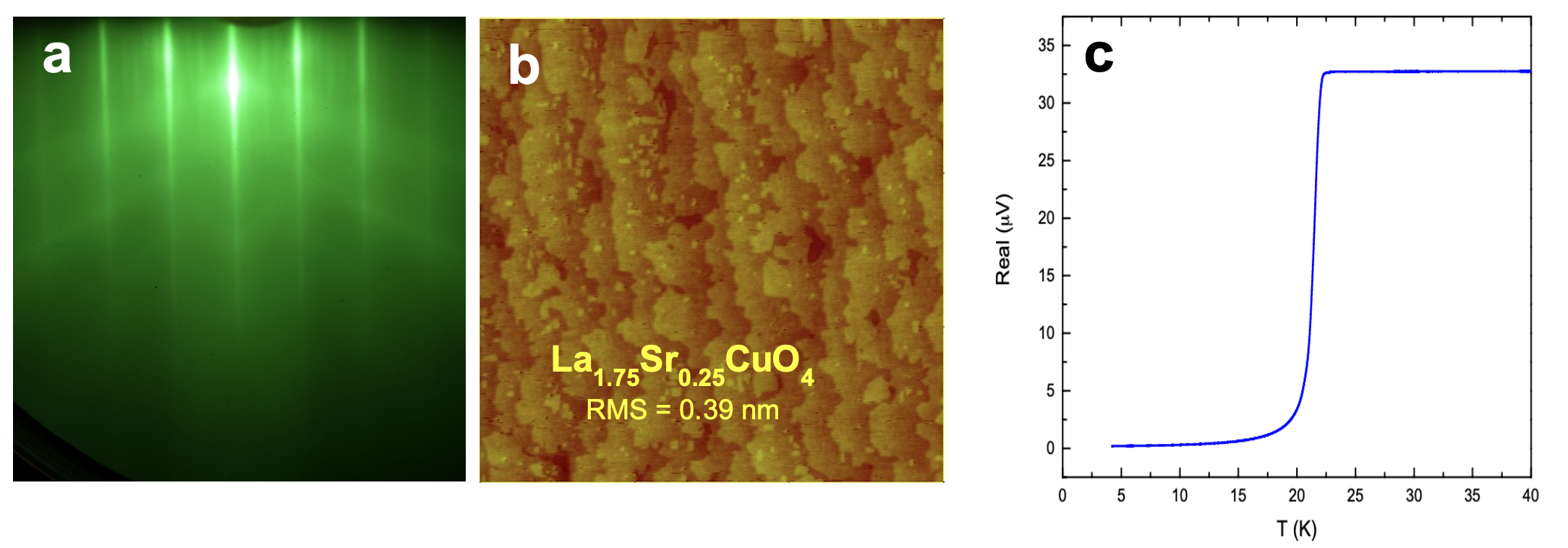}
    \caption{\textbf{Overdoped \LSCO{} $x=0.25$ film.} \textbf{a}, The \gls*{RHEED} pattern recorded at the end of film growth. \textbf{b}, The \gls*{AFM} image of the surface of the film. \textbf{c}, The real (reactive) part of the mutual inductance signal, showing the diamagnetic Meissner screening below $T_c = 22$~K.}
    \label{fig:films25}
\end{figure}

\begin{figure}
    \centering
    \includegraphics[width=0.8\linewidth]{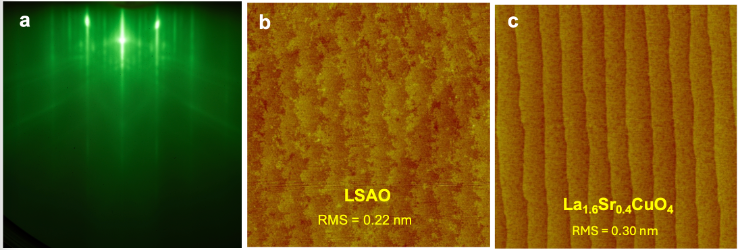}
    \caption{\textbf{Heavily overdoped \LSCO{} $x=0.40$ film.} \textbf{a}, The \gls*{RHEED} pattern recorded at the end of growth. \textbf{b}, The \gls*{AFM} image of the surface of the bare \LSAO{} substrate. \textbf{c}, The \gls*{AFM} image of the surface of the film.}
    \label{fig:films40}
\end{figure}

Here we present the characterization of the \LSCO{} films used in these measurements. \Gls*{RHEED} was used to monitor the film surface morphology and crystallinity in real time. For all five films, the \gls*{RHEED} patterns were indicative of single-crystal films with atomically flat surfaces; see Supplementary Figs.~\ref{fig:films00}a, \ref{fig:films08}a, \ref{fig:films16}a, \ref{fig:films25}a, and \ref{fig:films40}a. The oscillations of the intensity of the specular reflection of the electron beam indicated atomic-layer growth and provided an accurate measure of the film thickness from the monolayer count. The thickness was fixed at 40 unit cells (53~nm). Ex situ \gls*{AFM} showed \gls*{RMS} surface roughness of 0.42~nm for the $x=0$ film (Supplementary Fig.~\ref{fig:films00}c), 0.30~nm for $x=0.08$ (Supplementary Fig.~\ref{fig:films08}b), 0.32~nm for $x=0.15$ (Supplementary Fig.~\ref{fig:films16}c), 0.39~nm for $x=0.25$ (Supplementary Fig.~\ref{fig:films25}b), and 0.30~nm for $x=0.40$ (Supplementary Fig.~\ref{fig:films40}c). These values are very close to typical values for the bare \LSAO{} substrate (0.2~nm, Supplementary Figs.~\ref{fig:films00}b, \ref{fig:films16}b, and \ref{fig:films40}b). Moreover, the substrate steps, originating from the slight miscut, are projected onto the film surface, also confirming atomic-layer growth and surface flatness (see, for example, Supplementary Fig.~\ref{fig:films16}b,c). The contactless mutual-inductance technique was used to detect superconductivity (the Meissner effect), if any; it showed $T_c = 7$~K in the $x=0.08$ film (Supplementary Fig.~\ref{fig:films08}c), $T_c = 34$~K in the $x=0.15$ film (Supplementary Fig.~\ref{fig:films16}d), and $T_c = 22$~K in the $x=0.25$ film (Supplementary Fig.~\ref{fig:films25}c), while the other two were not superconducting.

\begin{figure}
    \centering
    \includegraphics[width=0.75\linewidth]{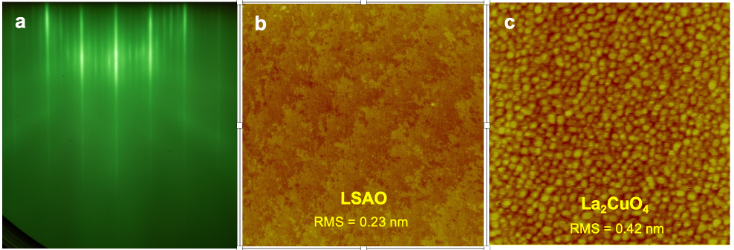}
    \caption{\textbf{Undoped \LCO{} film.} \textbf{a}, The \gls*{RHEED} pattern recorded at the end of film growth. \textbf{b}, The \gls*{AFM} image of the surface of the bare \LSAO{} substrate. \textbf{c}, The \gls*{AFM} image of the surface of the film.}
    \label{fig:films00}
\end{figure}

\begin{figure}
    \centering
    \includegraphics[width=0.85\linewidth]{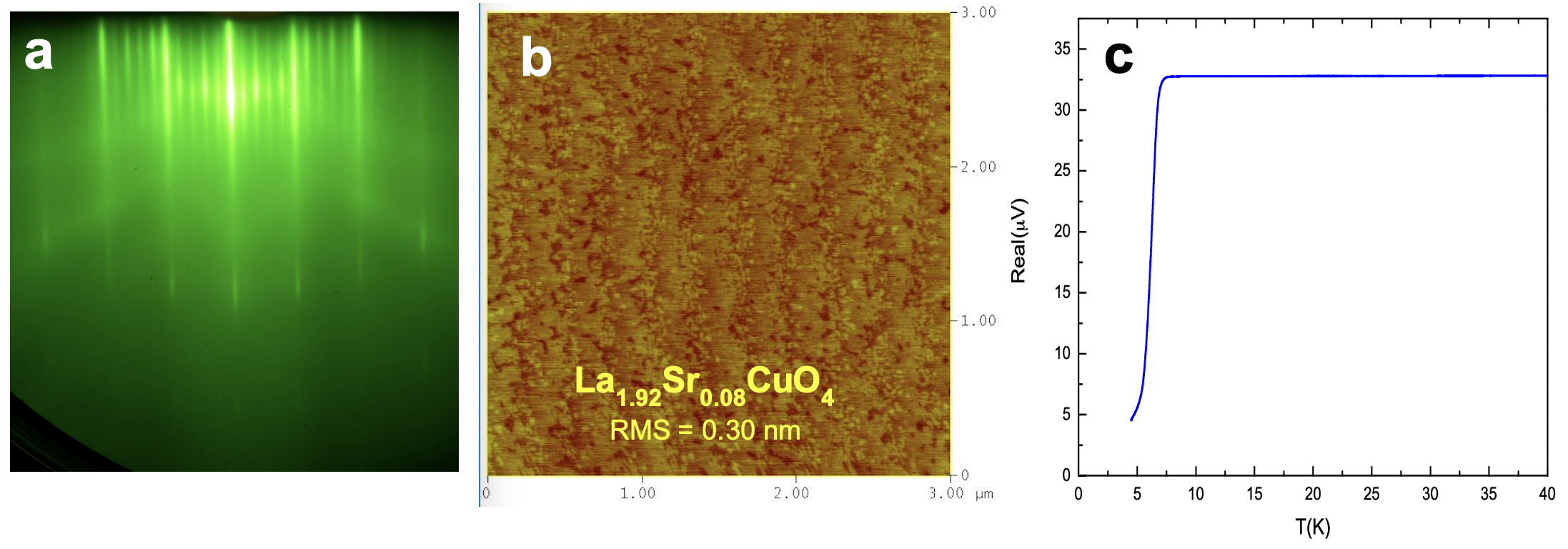}
    \caption{\textbf{Underdoped \LSCO{} film $x=0.08$.} \textbf{a}, The \gls*{RHEED} pattern recorded at the end of film growth. \textbf{b}, The \gls*{AFM} image of the surface of the film. \textbf{c}, The real (reactive) part of the mutual inductance signal, showing the diamagnetic Meissner screening below the superconducting transition temperature, $T_c = 7$~K.}
    \label{fig:films08}
\end{figure}

\FloatBarrier

\section*{Supplementary Note 2: Equilibrium O \texorpdfstring{$K$}{K}-edge XAS and RIXS versus doping}

\begin{figure}[htbp]
    \centering
    \includegraphics[]{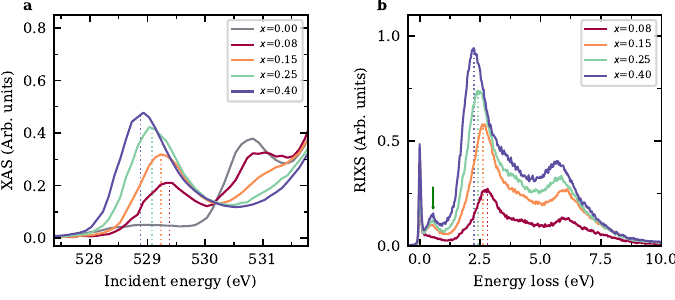}
    \caption{\textbf{Equilibrium electronic states.}
    \textbf{a}, Equilibrium O $K$-edge \gls*{XAS} spectra for \LSCO{} at different dopings $x$. Dotted lines mark the \gls*{ZRS} resonance.
    \textbf{b}, Corresponding O $K$-edge \gls*{RIXS} spectra measured at the maximum of the \gls*{ZRS} resonance with an energy resolution of 68.4~meV. The low-energy feature around 0.5~eV is associated with an acoustic plasmon and highlighted by the green arrow, and the peak around 2~eV is the \gls*{CT} exciton. Dotted lines mark the \gls*{CT} peak energy at each doping level.
}
    \label{supp:equilibrium}
\end{figure}

Supplementary Fig.~\ref{supp:equilibrium} summarizes the equilibrium O $K$-edge spectra that serve as the baseline for the time-resolved measurements. The \gls*{XAS} spectra (Supplementary Fig.~\ref{supp:equilibrium}a) show two pre-edge features near 529 and 530.5~eV, corresponding to the \gls*{ZRS} of hybridized O $2p$ and Cu $3d_{x^2-y^2}$ character and the \gls*{UHB} involving doubly occupied $3d_{x^2-y^2}$ states \cite{zhang1988effective, chen1991electronic, chen2013doping, brookes2015stability}. As doping increases, the \gls*{ZRS} gains spectral weight at the expense of the \gls*{UHB}, consistent with its origin \cite{chen1991electronic, chen2013doping, brookes2015stability}.

The \gls*{RIXS} spectra (Supplementary Fig.~\ref{supp:equilibrium}b), measured at the maximum of the \gls*{ZRS} resonance, grow in overall intensity with doping, consistent with the larger number of resonant states reflected in the enhanced \gls*{ZRS} absorption. With increasing hole doping, a peak around 0.5~eV emerges; its strong increase in intensity with doping associates it primarily with in-gap charge excitations of the doped holes, and momentum-resolved studies have identified it as an acoustic plasmon \cite{nag2020detection, hepting2023evolution, shen2026observation}. At higher energies, a manifold of \gls*{CT} excitations appears, the strongest and lowest in energy being the \gls*{CT} exciton around 2~eV. As the dotted lines show, this exciton drops in energy with increasing hole doping because its final state is more strongly affected by the Cu $3d_{x^2-y^2}$ Coulomb repulsion. This equilibrium softening contrasts with the light-induced hardening reported in the main text.

\FloatBarrier

\section*{Supplementary Note 3: Complementary \tlc{tr}XAS measurements}

\begin{figure}[htbp]
    \centering
    \includegraphics{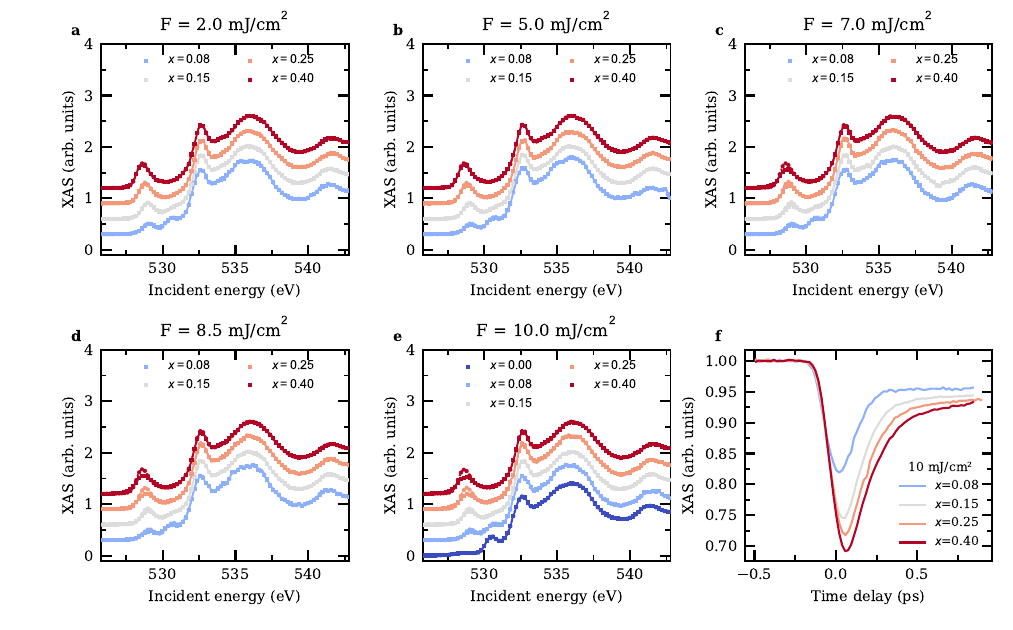}
    \caption{\textbf{Time-resolved x-ray absorption spectra and dynamics.} \textbf{a--e}, \gls*{trXAS} spectra for the measured doping levels and fluences, recorded at $T=24$~K at a delay of $t=0.1~\mathrm{ps}$. Squares and circles show the intensity with the laser on and off, respectively. \textbf{f}, Time traces for the four doped samples at a fluence of $F=10~\mathrm{mJ/cm^2}$.}
    \label{supp:trXAS for all fluence}
\end{figure}

We carried out O $K$-edge \acrfull*{trXAS} measurements over a range of doping levels and pump fluences, as summarized in Supplementary Fig.~\ref{supp:trXAS for all fluence}. In panels a--e, the figure compares spectra recorded with and without the pump at a fixed delay time of $t=0.1~\mathrm{ps}$. The chosen energy window spans the entire spectral region around the edge, including the \gls*{UHB} and \gls*{ZRS} pre-edge peaks in the 528--532~eV window \cite{zhang1988effective,chen2013doping,brookes2015stability}. Supplementary Figure~\ref{supp:trXAS for all fluence}f shows the time traces measured at the \gls*{ZRS} resonance for each doped sample at $F=10~\mathrm{mJ/cm^2}$. The traces show a prompt recovery after $t_0$.

The \gls*{trXAS} spectra shown in the main text were fitted using a Gaussian profile to account for the higher-energy feature around 531~eV, together with two pseudo-Voigt profiles describing the low-energy \gls*{ZRS} and \gls*{UHB} peaks, plus a constant background. The fit was restricted to the 521--531~eV energy range, under the assumption that higher-energy structures do not significantly affect the extracted positions of the two peaks. The time traces shown in Supplementary Fig.~\ref{supp:trXAS for all fluence}f were fitted using the same procedure described in the following section.

\newpage
\section*{Supplementary Note 4: Detailed fitting procedures for the trRIXS spectra and complementary measurements}

All \gls*{trRIXS} spectra were fit using the same model: the elastic line and plasmon peak were fitted with a pseudo-Voigt profile and a Lorentzian profile, respectively. Each of the three remaining peaks was fitted with a pseudo-Voigt profile. The fit was tested against other fit combinations, such as five pseudo-Voigt profiles or five Gaussians. All inelastic excitations were multiplied with the detailed-balance factor in the pre-$t_0$ window,
\begin{equation}
    n(\omega) =  1 + B(\omega)
\end{equation}
where $B(\omega) = \frac{1}{e^{\omega/k_BT} - 1}$ is the Bose factor, to account for the balance of thermal population between the energy-loss and energy-gain sides. To account for the nonequilibrium energy-gain population observed in the main text, we removed the detailed-balance factor for the plasmon, due to its strong broadening toward the energy-gain side, for the post-$t_0$ spectra, as in Ref.~\cite{jost2026collective}.

An example is displayed in Supplementary Fig.~\ref{supp:example} for a doping value of $x=0.40$ and a fluence of $F=10~\mathrm{mJ/cm^2}$, as a waterfall plot over time delay. Supplementary Figure~\ref{supp:fluence} shows the fluence dependence at a fixed doping of $x=0.40$, and Supplementary Fig.~\ref{supp:doping} shows the doping dependence at a fixed fluence of $F=10~\mathrm{mJ/cm^2}$.

\begin{figure}[htbp]
    \centering
    \includegraphics{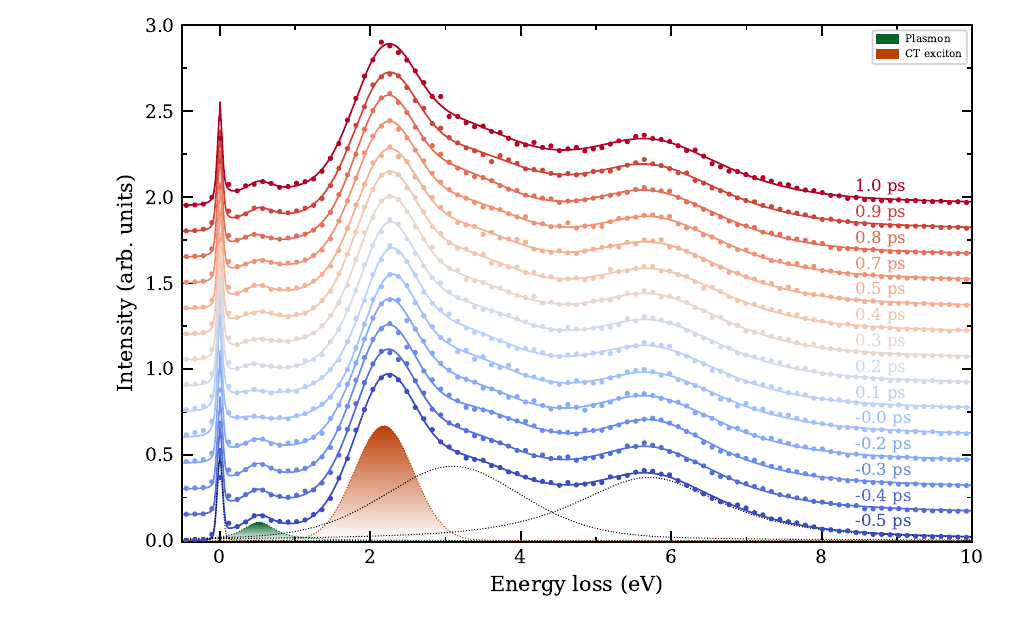}
    \caption{\textbf{Example of fitted spectral line shapes ($x=0.40$, $F=10~\mathrm{mJ/cm^2}$).} Green and orange peaks depict the plasmon and charge-transfer peaks, respectively.}
    \label{supp:example}
\end{figure}

\begin{figure}[htbp]
    \centering
    \includegraphics{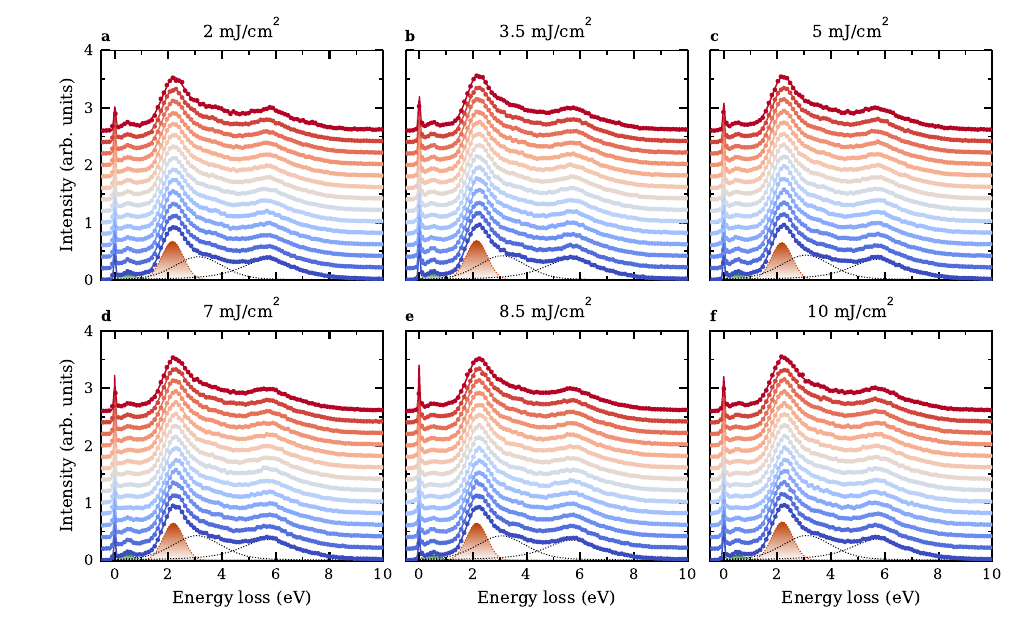}
    \caption{\textbf{Spectral line shapes versus fluence for $x=0.40$.} Delays are the same as in Supplementary Fig.~\ref{supp:example}, from $-0.5$~ps (blue) to $1$~ps (red), in $0.1$~ps steps.}
    \label{supp:fluence}
\end{figure}

\begin{figure}[htbp]
    \centering
    \includegraphics{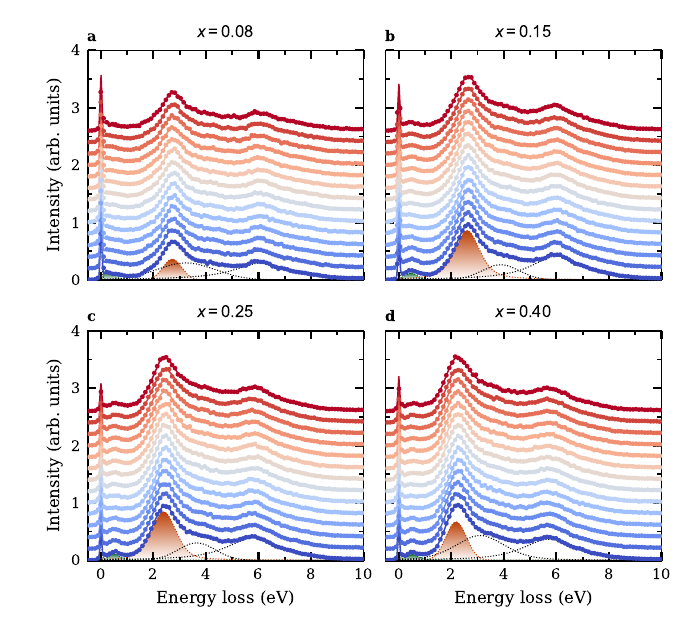}
    \caption{\textbf{Spectral line shapes versus doping for $F=10~\mathrm{mJ/cm^2}$.} Delays are the same as in Supplementary Fig.~\ref{supp:example}, from $-0.5$~ps (blue) to $1$~ps (red), in $0.1$~ps steps.}
    \label{supp:doping}
\end{figure}

\subsection*{A. Energy shift fitting}

All time-dependent traces were fitted using a recovery model consisting of a step-like onset followed by a single-exponential relaxation, convolved with the finite instrument time response. For each dataset $i$, we model the signal as
\begin{equation}
S_i(t)= A_i \,\Big[H(t-t_{0,i})\,e^{-(t-t_{0,i})/\tau_i}\Big] \ast G_{\sigma_i}(t) + c_i,
\label{eq:model_concept}
\end{equation}
where $A_i$ is the amplitude, $\tau_i$ is the recovery time constant, $t_{0,i}$
is the temporal overlap (``time zero''), and $H(t)$ is the Heaviside step function. The bracketed response is convolved with a normalized Gaussian $G_{\sigma_i}(t)$ of standard deviation $\sigma_i$ to represent the finite time resolution. The pump--probe cross-correlation is defined as

\begin{equation}
C(\Delta t)=\int_{-\infty}^{\infty} I_{\mathrm{pump}}(t)\,
I_{\mathrm{probe}}(t-\Delta t)\,dt,
\end{equation}

where $I_{\mathrm{pump}}$ is the pump intensity and $I_{\mathrm{probe}}(t-\Delta t)$ is the probe intensity. For approximately Gaussian pulses, $C(\Delta t)$ is Gaussian as well; its width represents the effective temporal resolution and broadens the measured dynamics via convolution with the underlying response. $c_i$ is a constant offset of the time trace.

Using the analytic expression for the convolution of a causal exponential with
a Gaussian, the fitted line shape can be rewritten as
\begin{equation}
S_i(t)= \frac{A_i}{2}e^{\left(\frac{\lambda_i^2\sigma_i^2}{2}-\lambda_i\,u_i\right)}
\operatorname{erfc}\!\left(\frac{\lambda_i\sigma_i^2-u_i}{\sqrt{2}\sigma_i}\right)+c_i,
\label{eq:model_erfc}
\end{equation}
with
\begin{equation}
u_i=t-t_{0,i},\quad \lambda_i=\frac{1}{\tau_i},
\end{equation}
where $\operatorname{erfc}$ is the complementary error function. This
expression corresponds to an exponential decay starting at $t_{0,i}$, broadened
by a Gaussian instrument response.

Each trace $y_i(t)$ was assigned initial independent parameters $\{A_i,\sigma_i,t_{0,i},c_i\}$. The recovery time $\tau$ was constrained to be the same for all traces at a given doping. Then, all traces were fit simultaneously in a single nonlinear least-squares minimization, using the \texttt{minimize} function from the Python library \texttt{lmfit}, by stacking the residuals from each dataset into one objective function $\mathbf{r}=\left\{\, y_i(t_j)-S_i(t_j)\,\right\}_{i,j}$, which is flattened into a one-dimensional residual vector for minimization. This global approach ensures that all datasets are treated identically. The same model function [Eqs.~\eqref{eq:model_concept} and \eqref{eq:model_erfc}] and global least-squares procedure were applied to both the charge-transfer and plasmon peaks, with different initial parameters.

\subsection*{B. Plasmon dependence}

\begin{figure}[htbp]
    \centering
    \includegraphics{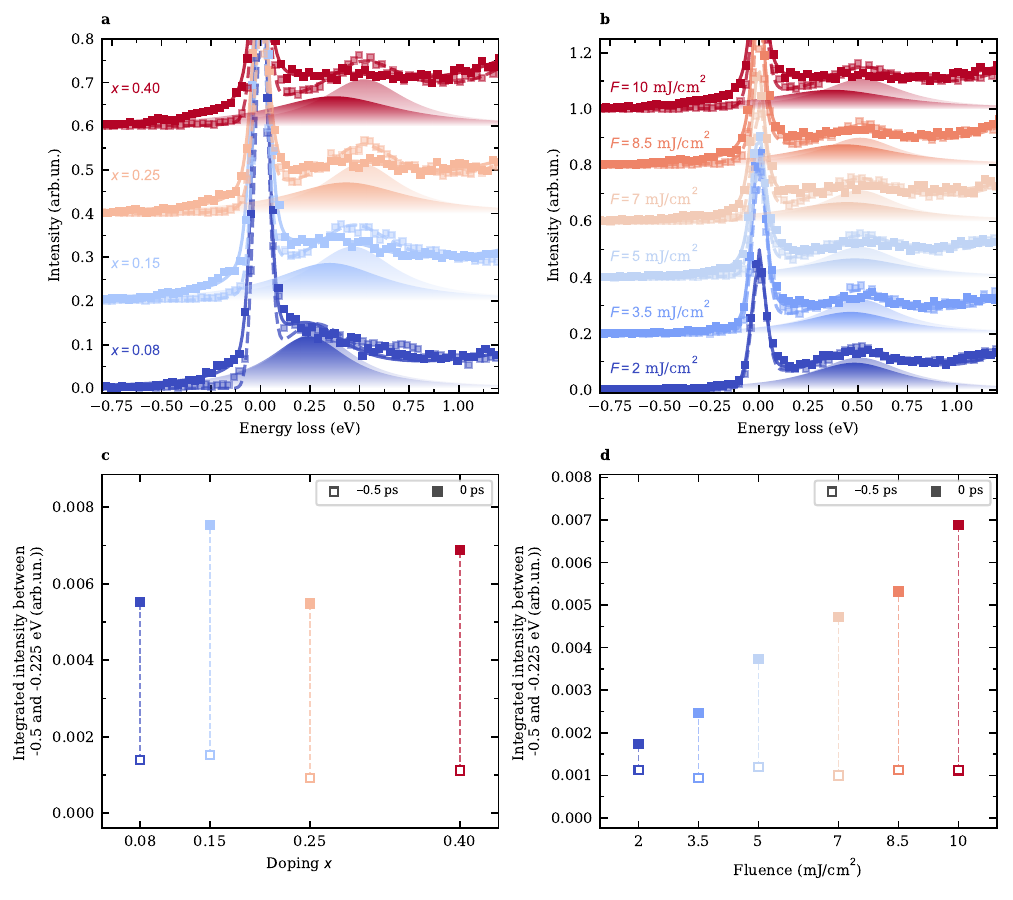}
    \caption{\textbf{Evolution of the plasmon peak with doping and fluence.} Data in \textbf{a},\textbf{b} are vertically offset for clarity.
    The left column displays a doping dependence at a fluence of 10~mJ/cm$^2$, and the right is for fluence at $x=0.4$. For each variable, we compare two cuts with respective delays of $-0.5$ and $0$~ps.
    \textbf{c},\textbf{d} Integrated intensities in the energy gain window [-0.5:-0.225] eV, for doping dependence at 10~mJ/cm$^2$ (c) and fluence dependence at $x=0.4$ (d).}
    \label{supp:plasmon}
\end{figure}

\begin{figure}[htbp]
    \centering
    \includegraphics{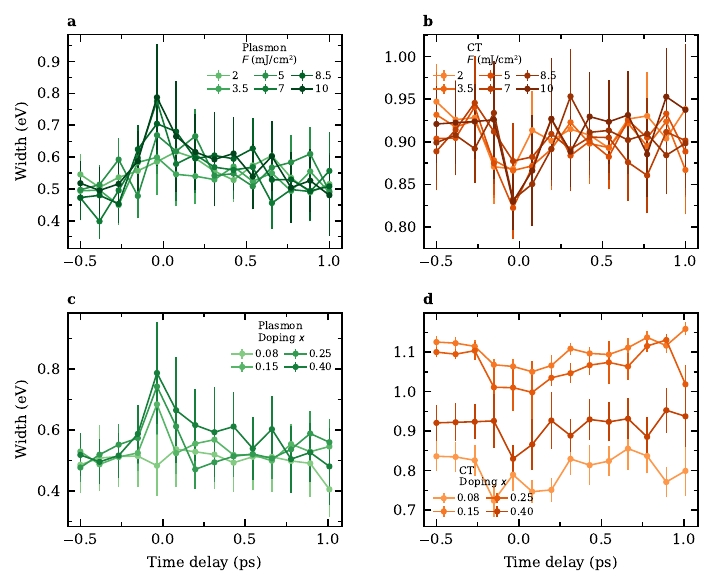}
    \caption{\textbf{Peak widths.} Plasmon (green) and \gls*{CT} (orange) peak widths versus time delay for different fluences (top row) and doping levels (bottom row).}
    \label{supp:widths}
\end{figure}

Supplementary Fig.~\ref{supp:plasmon} compares the plasmon response at two different delays, before and at $t_0$, for different doping levels and six excitation fluences. The curves in the upper panels are offset for clarity, highlighting the changes in the Lorentzian line shape used to model the plasmon excitation. Increasing either doping or fluence leads to more pronounced plasmon broadening and a larger energy shift. A comparison of panels (c) and (d) further reveals an enhancement of the anti-Stokes scattering integrated intensity between $-0.5$~eV and $-0.225$~eV with increasing fluence, consistent with a light-induced origin of this signal. At the highest fluence investigated, $F = 10~\mathrm{mJ/cm^2}$, panel (c) shows an energy gain response of roughly the same magnitude across the full doping range, from $x = 0.08$ to $0.40$. This weak doping dependence, together with the observation of similar behavior in electron-doped cuprates \cite{jost2026collective}, suggests that the underlying mechanism may be common to both hole- and electron-doped cuprates, for any doping content.

Supplementary Fig.~\ref{supp:widths} presents the fitted linewidths of the plasmon peak shown in Supplementary Fig.~\ref{supp:plasmon} and, for comparison, those of the \gls*{CT} peak discussed in the main text and shown in Supplementary Fig.~\ref{supp:example}. The plasmon linewidth increases by up to $300(100)~\mathrm{meV}$ at the highest fluence and doping level. At the lowest doping, $x = 0.08$, no pronounced prompt broadening is observed, consistent with the weak modification of the plasmon peak at $t_0$ in Supplementary Fig.~\ref{supp:plasmon}a. In contrast, the \gls*{CT} peak narrows at $t_0$, with a linewidth reduction of up to $100(50)~\mathrm{meV}$ at the highest fluence and doping level. The recovery times of both excitations are the same, on a timescale of less than 1~ps.

\FloatBarrier
\newpage
\section*{Supplementary Note 5: Second-order Floquet parameter renormalization}\label{sec:electron_conversion_comparison}
Here we explain the simplest Floquet approximation to the experiment. We consider the Floquet expansion up to only second order and map the effects of the pump onto effective renormalizations of the site energies, hopping, and interaction strengths, which can be used to compute the \gls*{CT} exciton in \gls*{RIXS}. The results account for about 70\% of the \gls*{CT} shift obtained from the full many-body Floquet calculation (Methods), the remainder arising from higher-order terms.

Near the center of the pump pulse ($t\sim0$), the Gaussian envelope varies slowly compared with the optical period, so we approximate the drive as continuous, with vector potential $A_y(t)=A_{0y}\cos\Omega t$. Under this periodic-driving assumption, the Hamiltonian in Eq.~(1) of the main text can be mapped to a steady-state Floquet Hamiltonian. Specifically, the Fourier series of the time-periodic Hamiltonian is formed by
\begin{equation}\label{eq:electron_Fourier_definition_N6}
    \mathcal H_m=\frac{\Omega}{2\pi}\int_{-\pi/\Omega}^{\pi/\Omega}e^{im\Omega t}\mathcal H(t)\,dt.
\end{equation}
Similarly, the wavefunction can also be expanded using Fourier series
\begin{equation}\label{eq:FloquetStates}
    \ket{\psi_\lambda(t)}=e^{-i\varepsilon_\lambda t}\sum_n e^{-in\Omega t}\ket{u_{\lambda n}}\,,
\end{equation}
defining the quasi-energy $\varepsilon_\lambda$ and basis $\ket{u_{\lambda n}}$. Substituting the Fourier expansions of Eqs.~\eqref{eq:electron_Fourier_definition_N6} and \eqref{eq:FloquetStates} into the time-dependent Schr\"odinger equation gives
\begin{equation}\label{eq:FloquetHam}
    \mathcal{H}_F=\sum_{m,n}(\mathcal{H}_{m-n}-m\Omega\delta_{mn})\ket{m}\bra{n}.
\end{equation}
Here $\ket{m}$ denotes the basis function $e^{-im\Omega t}$ in the extended Floquet space, and $\delta_{mn}$ is the Kronecker delta.

To derive the explicit form of Eq.~\eqref{eq:FloquetHam}, we switch to the momentum-space representation
\begin{equation}
 d_{i\sigma}=\frac1{\sqrt N}\sum_{\mathbf k}e^{i\mathbf k\cdot\mathbf r_i}d_{\mathbf k\sigma},
 \qquad
 p_{j\alpha\sigma}=\frac1{\sqrt N}\sum_{\mathbf k}e^{i\mathbf k\cdot\mathbf r_{j}}p_{\alpha\mathbf k\sigma},
 \label{eq:electron_spatial_Fourier_N6}
\end{equation}
where $N$ is the number of CuO$_2$ unit cells, and $\mathbf r_i$ and $\mathbf r_j$ are orbital positions in Eq.~(1) of the main text. In the momentum-space representation, the Hamiltonian of the three-band Emery model is
\begin{widetext}
\begin{equation}\label{eq:electron_full_Hamiltonian_N6}
\begin{aligned}
    \mathcal H={}&\sum_{\mathbf k\sigma}
        \begin{pmatrix}d_{\mathbf k\sigma}^\dagger&p_{x\mathbf k\sigma}^\dagger&p_{y\mathbf k\sigma}^\dagger
    \end{pmatrix}
    \begin{pmatrix}
    \epsilon_d&-2it_{pd}\sin\frac{k_x}{2}&-2it_{pd}\sin\frac{k_y}{2}\\
     2it_{pd}\sin\frac{k_x}{2}&\epsilon_p&-4t_{pp}\sin\frac{k_x}{2}\sin\frac{k_y}{2}\\
     2it_{pd}\sin\frac{k_y}{2}&-4t_{pp}\sin\frac{k_x}{2}\sin\frac{k_y}{2}&\epsilon_p
    \end{pmatrix}
    \begin{pmatrix}d_{\mathbf k\sigma}\\p_{x\mathbf k\sigma}\\p_{y\mathbf k\sigma}\end{pmatrix}\\[2mm]
    &+\sum_i U_d n_{i\uparrow}^dn_{i\downarrow}^d
    +\sum_{j\alpha}U_p n_{j\alpha\uparrow}^pn_{j\alpha\downarrow}^p.
    \end{aligned}
\end{equation}
\end{widetext}
For convenience, we denote the kinetic energy term (the first term) in Eq.~\eqref{eq:electron_full_Hamiltonian_N6} as $\mathcal H_{\rm kin}$ and the interaction terms (the last two terms) as $\mathcal H_U$. The symbol $\mathcal H_0$ is reserved for the zeroth Fourier harmonic defined below.

To mimic the light--matter interaction, we employ the Peierls substitution $k_y\to k_y-A_y(t)$ with the vector potential $A_y(t)$ defined above. Applying Eq.~\eqref{eq:electron_Fourier_definition_N6} to Eq.~\eqref{eq:electron_full_Hamiltonian_N6} gives various terms of the Fourier series. Specifically, the zeroth harmonic is
\begin{equation}\label{eq:electron_H0_restored}
 \mathcal H_0=\sum_{\mathbf k\sigma}
 \begin{pmatrix}d_{\mathbf k\sigma}^\dagger&p_{x\mathbf k\sigma}^\dagger&p_{y\mathbf k\sigma}^\dagger\end{pmatrix}
 \begin{pmatrix}
 \epsilon_d&-ia&-ic\\
 ia&\epsilon_p&-b\\
 ic&-b&\epsilon_p
 \end{pmatrix}
 \begin{pmatrix}d_{\mathbf k\sigma}\\p_{x\mathbf k\sigma}\\p_{y\mathbf k\sigma}\end{pmatrix}
 +\mathcal H_U\,,
\end{equation}
with coefficients
\begin{align}\label{eq:electron_harmonics_restored}
 a=2t_{pd}\sin(k_x/2),\qquad b=4t_{pp}\sin(k_x/2)\sin(k_y/2)\mathcal J_0(A_{0y}/2),\qquad c=2t_{pd}\sin(k_y/2)\mathcal J_0(A_{0y}/2).
\end{align}
Here, $\mathcal J_m$ is the Bessel function of the first kind. The nonzero harmonics are
\begin{equation}\label{eq:electron_nonzero_harmonics_N4}
 \mathcal H_{\pm m}=\sum_{\mathbf k\sigma}
 \begin{pmatrix}d_{\mathbf k\sigma}^\dagger&p_{x\mathbf k\sigma}^\dagger&p_{y\mathbf k\sigma}^\dagger\end{pmatrix}
 \begin{pmatrix}
 0&0&-iA_m\\
 0&0&-B_m\\
 iA_m&-B_m&0
 \end{pmatrix}
 \begin{pmatrix}d_{\mathbf k\sigma}\\p_{x\mathbf k\sigma}\\p_{y\mathbf k\sigma}\end{pmatrix}
  ,\qquad m\ge1\,,
\end{equation}
with coefficients
\begin{align}\label{eq:electron_harmonics_nonzero_N4}
 A_m=2t_{pd}\mathcal J_m\left(\frac{A_{0y}}{2}\right)\sin\left(\frac{k_y}{2}-\frac{m\pi}{2}\right),\qquad\text{and}\qquad B_m&=4t_{pp}\sin\left(\frac{k_x}{2}\right)\mathcal J_m\left(\frac{A_{0y}}{2}\right)\sin\left(\frac{k_y}{2}-\frac{m\pi}{2}\right).
\end{align}
Since $\mathcal H_U$ is time independent, it enters only the zeroth harmonic. Note that the cosine drive preserves time-reversal symmetry, leading to the identity $\mathcal H_{-m}=\mathcal H_m$.

The Floquet Hamiltonian remains a many-body Hamiltonian. A rigorous solution of the Floquet steady states requires a full diagonalization of Eq.~\eqref{eq:FloquetHam} in the extended space, which is in principle infinite dimensional because $m$ runs over all integers. It also requires a careful identification of which Floquet state is occupied in the driven steady state (Methods). To obtain an intuitive correction to the Hamiltonian terms in Eq.~\eqref{eq:electron_H0_restored} that can be compared directly with the experiment, we instead use the high-frequency (van Vleck) expansion \cite{eckardt2015highfrequency}, an expansion in powers of $1/\Omega$ that becomes exact in the high-frequency limit. Up to second order, it reads
\begin{equation}\label{eq:electron_expansion_orders_N4}
 \mathcal H_{\rm eff}\approx\mathcal H_F^{(0)}+\mathcal H_F^{(1)}+\mathcal H_F^{(2)}.
\end{equation}
The zeroth-order term is the full-period average of the time-dependent Hamiltonian, $\mathcal H_F^{(0)}=(\Omega/2\pi)\int_0^{2\pi/\Omega}\mathcal H(t)\,dt$, i.e., the zeroth harmonic $\mathcal H_0$ of Eq.~\eqref{eq:electron_H0_restored}. It renormalizes the hopping integrals that have a component along the pump polarization ($b$ and $c$) by the Bessel factor $\mathcal J_0(A_{0y}/2)$ but leaves the site energies and interaction terms unchanged. The first-order expansion in Eq.~\eqref{eq:electron_expansion_orders_N4} is
\begin{equation}
 \mathcal H_F^{(1)}=\sum_{m=1}^{\infty}\frac{[\mathcal H_{-m},\mathcal H_m]}{m\Omega}.
 \label{eq:electron_first_order_N4}
\end{equation}
It vanishes because $\mathcal H_{-m}=\mathcal H_m$, a consequence of the time-reversal symmetry of the drive. Corrections to the site energies therefore first appear at second order.

The most important correction in our work is the second-order term, given by
\begin{equation}\label{eq:electron_general_expansion_N6}
 \mathcal H_F^{(2)}=
 \sum_{m\ne0}\frac{[\mathcal H_m,[\mathcal H_0,\mathcal H_{-m}]]}{2m^2\Omega^2}
 +\sum_{m\ne0}\sum_{\substack{n\ne0\\n\ne m}}
 \frac{[\mathcal H_{-n},[\mathcal H_{n-m},\mathcal H_m]]}{3mn\Omega^2}=
 \sum_{m\ne0}\frac{[\mathcal H_m,[\mathcal H_0,\mathcal H_{-m}]]}{2m^2\Omega^2}.
\end{equation}
Of these two terms, the second vanishes because the nonzero harmonic matrices at each $\mathbf k$ are proportional and commute. The remaining double commutator contains the kinetic-energy and interaction terms of $\mathcal H_0$ in Eq.~\eqref{eq:electron_H0_restored}.

For the second-order correction arising from the kinetic-energy term in Eq.~\eqref{eq:electron_H0_restored}, substitution into Eq.~\eqref{eq:electron_general_expansion_N6} leads to the diagonal entries
\begin{equation}\label{eq:electron_diagonal_k_N6}
 E_d(\mathbf k)=\epsilon_d+
 \frac{4t_{pd}^2(\epsilon_p-\epsilon_d)+8t_{pd}^2t_{pp}(1-\cos k_x)}{\Omega^2}
 \sum_{m=1}^{\infty}\frac{\mathcal J_m(A_{0y}/2)^2}{m^2}[1-(-1)^m\cos k_y].
\end{equation}
\begin{equation}
 E_{p_x}(\mathbf k)=\epsilon_p+
 \frac{8t_{pd}^2t_{pp}(1-\cos k_x)}{\Omega^2}
 \sum_{m=1}^{\infty}\frac{\mathcal J_m(A_{0y}/2)^2}{m^2}[1-(-1)^m\cos k_y].
 \label{eq:electron_diagonal_px_N4}
\end{equation}
\begin{equation}
 E_{p_y}(\mathbf k)=\epsilon_p+
 \frac{-4t_{pd}^2(\epsilon_p-\epsilon_d)-16t_{pd}^2t_{pp}(1-\cos k_x)}{\Omega^2}
 \sum_{m=1}^{\infty}\frac{\mathcal J_m(A_{0y}/2)^2}{m^2}[1-(-1)^m\cos k_y].
\end{equation}
It is worth noting that these diagonal entries deviate from the site-energy form in Eq.~\eqref{eq:electron_full_Hamiltonian_N6}, where the Floquet-induced momentum-dependent parts describe long-range hopping between orbitals of the same type on different sites. To extract the on-site terms in Eq.~\eqref{eq:electron_full_Hamiltonian_N6}, we average over the Brillouin zone, i.e., $E_\nu(A_{0y})=(2\pi)^{-2}\int_{-\pi}^{\pi}dk_x\int_{-\pi}^{\pi}dk_y\,E_\nu(\mathbf k)$ for $\nu=d,p_x,p_y$. This average leads to the effective site energies:
\begin{equation}
 E_d(A_{0y})=\epsilon_d+
 \frac{4t_{pd}^2(\epsilon_p-\epsilon_d)+8t_{pd}^2t_{pp}}{\Omega^2}
 \sum_{m=1}^{\infty}\frac{\mathcal J_m(A_{0y}/2)^2}{m^2}.
 \label{eq:electron_onsite_d_N4}
\end{equation}
\begin{equation}
 E_{p_x}(A_{0y})=\epsilon_p+
 \frac{8t_{pd}^2t_{pp}}{\Omega^2}
 \sum_{m=1}^{\infty}\frac{\mathcal J_m(A_{0y}/2)^2}{m^2}.
 \label{eq:electron_onsite_px_N4}
\end{equation}
\begin{equation}
 E_{p_y}(A_{0y})=\epsilon_p+
 \frac{-4t_{pd}^2(\epsilon_p-\epsilon_d)-16t_{pd}^2t_{pp}}{\Omega^2}
 \sum_{m=1}^{\infty}\frac{\mathcal J_m(A_{0y}/2)^2}{m^2}.
 \label{eq:electron_onsites_restored}
\end{equation}

The Hartree terms of the Floquet-dressed interactions also contribute to the correction to the site energies. Substituting the interaction terms $\mathcal{H}_U$ in Eq.~\eqref{eq:electron_H0_restored} into Eq.~\eqref{eq:electron_general_expansion_N6} leads to the effective Hubbard-like interaction strengths:
\begin{equation}
 U_d^{\rm F}(A_{0y})=U_d-8U_dt_{pd}^2\sum_{m=1}^{\infty}\frac{\mathcal J_m(A_{0y}/2)^2}{m^2\Omega^2}.
 \label{eq:electron_deltaU_d_N4}
\end{equation}
\begin{equation}
 U_{p_x}^{\rm F}(A_{0y})=U_p-16U_pt_{pp}^2\sum_{m=1}^{\infty}\frac{\mathcal J_m(A_{0y}/2)^2}{m^2\Omega^2}.
 \label{eq:electron_deltaU_px_N4}
\end{equation}
\begin{equation}
 U_{p_y}^{\rm F}(A_{0y})=U_p-(8U_pt_{pd}^2+16U_pt_{pp}^2)\sum_{m=1}^{\infty}\frac{\mathcal J_m(A_{0y}/2)^2}{m^2\Omega^2}.
 \label{eq:electron_deltaU_restored}
\end{equation}
These interaction parameters, together with the Floquet-dressed hoppings of Eq.~\eqref{eq:electron_harmonics_restored} and the effective site energies of Eqs.~\eqref{eq:electron_onsite_d_N4}--\eqref{eq:electron_onsites_restored}, define the effective Hamiltonian used for the Floquet \gls*{RIXS} calculation described at the end of this Note.

The Floquet-dressed value of $\Delta$, up to second order, is
\begin{equation}\label{eq:Delta_Floquet_N4}
 \Delta^{\rm F}(A_{0y})=\Delta+ \left(-8t_{pd}^2\Delta+24t_{pd}^2t_{pp}+16U_pt_{pp}^2\right) \sum_{m=1}^{\infty}\frac{\mathcal J_m(A_{0y}/2)^2}{m^2\Omega^2}.
\end{equation}
This equation reflects the Floquet-induced correction to the charge-transfer energy, which dominates the \gls*{RIXS} peak discussed in the main text.

To evaluate the effect of the Floquet dressing on the \gls*{RIXS} spectrum, we replace the equilibrium model parameters by their Floquet-renormalized counterparts, namely the dressed hoppings of Eq.~\eqref{eq:electron_harmonics_restored}, the effective site energies of Eqs.~\eqref{eq:electron_onsite_d_N4}--\eqref{eq:electron_onsites_restored} and the effective interactions of Eqs.~\eqref{eq:electron_deltaU_d_N4}--\eqref{eq:electron_deltaU_restored}. This replacement is made in both the valence Hamiltonian $\mathcal H$ [Eq.~(1) of the main text] and the core-hole Hamiltonian $\mathcal H'$ [Eq.~(2) of the main text]. Because the resulting effective Hamiltonian is time independent, the spectrum follows from the equilibrium (Kramers--Heisenberg) \gls*{RIXS} cross section
\begin{equation}\label{eq:RIXS_KH_N5}
    I(\mathbf q,\omega,\omega_{\rm i}) = \frac{1}{\pi}\,\text{Im}\bra{\Psi_{\rm f}}\frac{1}{\mathcal{H}-E_{GS}-\omega-i0^+}\ket{\Psi_{\rm f}}\,,
\end{equation}
rather than from the time-dependent \gls*{trRIXS} cross section of Eq.~(5) of the main text. Here the final-state wavefunction is
\begin{equation}\label{eq:Psi_f_N5}
    \ket{\Psi_{\rm f}} = \sum_{j,\sigma}e^{i\mathbf q\cdot\mathbf r_j}\,\mathcal{D}_{j\sigma}^\dagger \frac{1}{\mathcal{H}'-E_{GS}-\omega_{\rm i}-i\Gamma}\mathcal{D}_{j\sigma}\ket{GS}\,,
\end{equation}
where $\ket{GS}$ and $E_{GS}$ are the ground-state wavefunction and eigenenergy, $\omega_{\rm i}$ is the incident photon energy, $\omega$ is the energy loss, $\Gamma$ is the inverse core-hole lifetime, and $\mathcal D_{j\sigma}$ is the term of the dipole operator in Eq.~(3) of the main text acting at oxygen site $j$ with spin $\sigma$. The \gls*{CT} peak shift extracted from these spectra captures approximately 70\% of the \gls*{CT} peak shift obtained from the full many-body Floquet theory and is shown in Supplementary Fig.~\ref{fig:localU_floquet_revision}.

\begin{figure}[htbp]
 \centering
\includegraphics{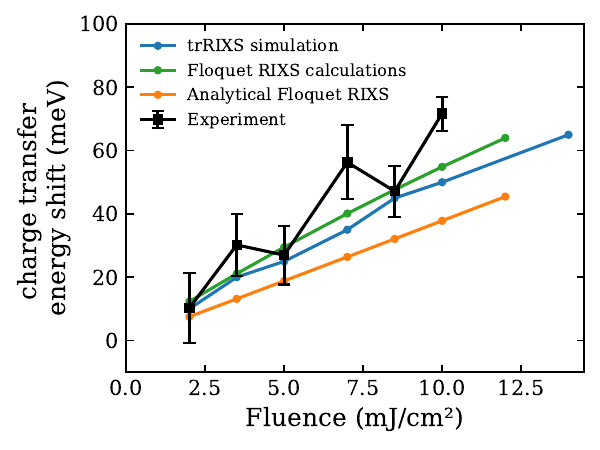}
  \caption{\gls*{CT} peak shift versus pump fluence: numerical \gls*{trRIXS} simulation (blue), analytical second-order Floquet calculation (orange, Supplementary Note 5), many-body Floquet \gls*{RIXS} simulation (green, Methods) and experiment (black).}
 \label{fig:localU_floquet_revision}
\end{figure}

\bibliographystyle{naturemag}
\bibliography{refs}